\documentclass[
aps,
pra,
reprint,
amsmath,
amssymb,
superscriptaddress,
longbibliography,
floatfix
]{revtex4-2}

\usepackage{amsmath,amssymb,amsfonts,amsthm,mathtools,bm}

\usepackage{graphicx}
\usepackage{multirow}
\usepackage{adjustbox}
\usepackage{amsmath}

\usepackage{tabularx}
\usepackage{array}
\usepackage{float}
\usepackage{tikz}
\usetikzlibrary{positioning}

\usepackage{physics}

\usepackage[sc,osf]{mathpazo}
\usepackage{hyperref}

\usepackage[english]{babel}

\usepackage{xcolor}
\usepackage{outlines}

\newcolumntype{C}{>{\centering\arraybackslash}X}

\definecolor{green2}{RGB}{0,100,0}

\begin{document}
\raggedbottom
\title{Analysis of Block-Encoding Strategies for QSVT-Based Quantum Simulation of Linearized Vlasov Dynamics}

\author{Diwaskar Rai}
\email{diwaskarrai.797@gmail.com}
\affiliation{Department of Physics, Indian Institute of Technology Tirupati, Tirupati 517619, India}

\author{Rahul V}
\email{ph22d002@iittp.ac.in}
\affiliation{Department of Physics, Indian Institute of Technology Tirupati, Tirupati 517619, India}

\author{Reetesh Kumar Gangwar}
\email{reetesh@iittp.ac.in}
\affiliation{Department of Physics, Indian Institute of Technology Tirupati, Tirupati 517619, India}

\author{S. Aravinda}
\email{aravinda@iittp.ac.in}
\affiliation{Department of Physics, Indian Institute of Technology Tirupati, Tirupati 517619, India}

\begin{abstract}
Quantum algorithms offer new approaches to solving differential equations, but their efficiency depends on how the governing operators are implemented as quantum circuits. We investigate this challenge through quantum singular value transformation (QSVT)-based Hamiltonian simulation of linearized Vlasov dynamics in electrostatic and magnetized regimes.  In QSVT-based Hamiltonian simulation, a normalized Hamiltonian is embedded as a subblock of a larger unitary operator by a procedure known as block-encoding. Since block-encoding normalization influences the number of QSVT queries, while its circuit implementation determines the cost of each query, we compare four block-encoding approaches in terms of normalization factors, qubit requirements, and circuit depths. Among these, a lookup-assisted state-preparation approach, which we refer to as QROM-style block-encoding, achieves the lowest two-qubit depth per QSVT evolution step for the electrostatic system, with an approximately eightfold reduction relative to unitary dilation. For the magnetized system, we develop a structure-aware QROM-style block encoding that reduces the block-encoding two-qubit depth by more than two orders of magnitude relative to the same reference method. The simulated electric-field dynamics agree with classical numerical solutions, reproducing electrostatic Landau damping and the response to different background magnetic field and initial magnetic perturbations. For the electrostatic system, we also investigate zero-noise extrapolation (ZNE) under a thermal-relaxation noise model, finding that quadratic extrapolation reduces the average simulation error.

\end{abstract}

\maketitle


\section{Introduction}
Quantum computing has witnessed significant progress in recent years, with advances in programmable quantum processors and the implementation of increasingly complex quantum operations~\cite{kim2023utility,bluvstein2024logical,ransford2026ion}. Experimental demonstrations of logical-qubit operations and fault-tolerant quantum gates have further strengthened the prospects of reliable quantum computation~\cite{postler2022faulttolerant,butt2026logical,bluvstein2026faulttolerant}. Progress in quantum error correction, including the suppression of logical errors through increasingly effective encoding, represents another important milestone~\cite{google2023surface,google2025qec}. These developments represent important progress toward fault-tolerant quantum computation, although significant challenges remain before large-scale implementations become practical~\cite{preskill2025megaquop}. Alongside these advances, identifying problems where quantum algorithms can offer meaningful computational advantages remains an important area of research~\cite{huang2026quantumadvantage}. These developments have encouraged growing interest in quantum algorithms for scientific computing, particularly for problems that are computationally demanding on classical computers. Among these, differential equations play a central role in describing physical phenomena such as wave propagation, diffusion, fluid dynamics, and kinetic transport. Their numerical solution can become computationally expensive, especially for large-scale and high-dimensional systems~\cite{han2018highdim,tyranowski2023symplectic}. This has motivated quantum algorithms for differential equations, including linear ODEs~\cite{berry2017ode}, wave and elliptic equations~\cite{costa2019wave,childs2021pde}, and PDEs using Schr\"odingerization and Hamiltonian simulation~\cite{jin2024schrodingerization,sato2024pde}.

Among these approaches, Hamiltonian simulation provides a framework for solving differential equations whose dynamics can be expressed as unitary evolution generated by a Hermitian operator \(H\). Early approaches to Hamiltonian simulation employed Trotter--Suzuki product formulas~\cite{suzuki1992general,childs2021theory}, while later developments in quantum signal processing (QSP) and qubitization achieved optimal query complexity~\cite{low2017qsp,low2019hamiltonian}. These methods were then generalized to quantum singular value transformation (QSVT), which implements polynomial transformations of block-encoded operators, where a matrix is embedded as a sub-block of a larger unitary~\cite{gilyen2019qsvt}. While QSVT offers attractive theoretical complexity, with a leading dependence on the product $\alpha t$, its overall circuit costs also depend on the implementation of the block encoding.

The Vlasov equation describes the evolution of the particle distribution function in phase space under electromagnetic fields, providing a kinetic description of collisionless plasmas. Its high-dimensional phase space makes numerical simulations computationally demanding. Quantum approaches have been developed for linearized Vlasov dynamics~\cite{engel2021vlasov}, cold plasma waves~\cite{novikau2022cold}, and collisional kinetic models~\cite{ameri2023vlasov}. QSVT-based Hamiltonian simulation has been applied to the linearized Vlasov--Poisson equation~\cite{toyoizumi2024qsvtHS}, while other studies have investigated circuit encoding for kinetic plasma problems~\cite{novikau2024kinetic} and hybrid quantum--classical Vlasov--Maxwell simulation~\cite{higuchi2025vlasov}. More recent work includes Trotter--Suzuki and THRIFT methods for linearized plasma dynamics~\cite{paul2026thrift}.

For the linearized Vlasov--Poisson system, previous work established approximation-error and query-complexity bounds and reproduced Landau damping~\cite{toyoizumi2024qsvtHS}.Although their formulation provides state-preparation-based block-encoding circuit structures, their complexity analysis assumes efficient data-dependent rotations without explicitly accounting for the synthesis of elementary gates~\cite{toyoizumi2024qsvtHS}. Motivated by these developments, we investigate QSVT-based Hamiltonian simulation of the electrostatic Vlasov--Poisson and magnetized Vlasov--Maxwell systems, focusing on the circuit-level cost of their block-encoding implementations.

We compare four block-encoding approaches: lookup-assisted state preparation (referred to here as QROM-style), Fast One-Qubit-Controlled Select LCU (FOQCS-LCU)~\cite{DellaChiara2025}, unitary dilation, and Fast Approximate Quantum Circuits for Block-Encodings (FABLE), with the latter two serving as baseline constructions. The QROM-style construction uses explicitly synthesized, lookup-assisted state preparation without assuming idealized quantum-memory access. We compare the normalization factors, qubit requirements, and compiled circuit depths. For the electrostatic Vlasov--Poisson system, QROM achieves approximately eightfold reduction in two-qubit depth for the complete QSVT-OAA circuit per evolution step relative to unitary dilation at $N_v=31$. FOQCS-LCU also achieves a lower two-qubit circuit depth than unitary dilation, although this comes with a larger normalization factor and increased ancilla requirements.

We further develop a structure-aware QROM-assisted LCU construction for the magnetized Vlasov--Maxwell Hamiltonian, exploiting its streaming, magnetic coupling, and field--particle interaction terms. At $N_v=32$ per velocity direction, this reduces the block-encoding two-qubit depth by more than two orders of magnitude relative to unitary dilation.  We validate the simulated electric-field dynamics against classical matrix exponentiation. For the electrostatic system, we study thermal-relaxation noise and apply linear and quadratic zero-noise extrapolation (ZNE), observing a reduction in the average simulation error, particularly with quadratic extrapolation~\cite{Temme2017,cai2023mitigation}.

The remainder of this paper is organized as follows. Section~\ref{sec2} presents the Hermitian formulation of the linearized Vlasov system and the theoretical framework of block encoding and QSVT-based Hamiltonian simulation. Section~\ref{sec3} describes the circuit implementations and simulation procedures for the electrostatic and magnetized systems. Section~\ref{sec4} presents the resource comparisons, numerical time-evolution results, and error-mitigation analysis. Finally, Sec.~\ref{sec5} summarizes the conclusions.

\section{Formalism}
The quantum simulation of linearized Vlasov dynamics requires a suitable representation of the governing equations and their implementation as quantum operators. In this section, we establish the theoretical framework for block encoding and QSVT-based Hamiltonian simulation, together with the Hermitian formulation of the linearized Vlasov systems.
\label{sec2}
\subsection{Block encoding}
Block-encoding is a method of representing a non-unitary matrix as a sub-block of a larger unitary operator. A unitary U is called $(\alpha,a,\epsilon)$-block encoding of A if:
 \begin{equation}
     ||A-\alpha(\langle0^a|\otimes I)U(|0^a\rangle \otimes I)||\leq \epsilon
 \end{equation}
 where $\alpha$ is a normalization factor, $a$ is the number of ancilla qubits, and $\epsilon$ is the approximation error.

 Block encoding can be done in several ways depending on the structure and properties of the matrix being encoded. Different constructions may represent the same target matrix but differ in circuit realization and resource requirements. In this work we have considered four block encoding approaches: unitary dilation, FABLE \cite{camps2022fable}, linear combination of unitaries (LCU) \cite{DellaChiara2025}, and state-preparation based block encoding \cite{gilyen2019qsvt,engel2021vlasov}.
 \paragraph{Unitary Dilation}\label{unitarydilation}
 For a Hermitian matrix \(H\), let \(\widetilde H=H/\alpha\), where \(\alpha\geq\|H\|\). A unitary dilation of \(\widetilde H\) is given by

\[
U_H=
\begin{pmatrix}
\widetilde H & \sqrt{I-\widetilde H^2}\\
\sqrt{I-\widetilde H^2} & -\widetilde H
\end{pmatrix},
\]

whose upper-left block reproduces \(H/\alpha\), yielding an \((\alpha,1,0)\)-block encoding of \(H\).

 \paragraph{Fast Approximate Block-Encodings (FABLE)}
 FABLE (Fast Approximate Quantum Circuits for Block-Encodings),
proposed by Camps and Van Beeumen~\cite{camps2022fable},
constructs a block encoding of a matrix
$A=[a_{ij}]\in\mathbb{C}^{N\times N}$, where $N=2^n$ and
$|a_{ij}|\leq 1$. For real matrices, each entry determines an
$R_y$ rotation with angle $2\arccos(a_{ij})$. For complex
matrices, the magnitude is encoded by an $R_y$ rotation with
angle $2\arccos|a_{ij}|$, followed by an $R_z$ rotation with
angle $-2\arg(a_{ij})$ to encode the phase. Each angle table is
transformed separately using the Walsh--Hadamard transform
and arranged in Gray-code order. The resulting uniformly
controlled rotations are implemented using single-qubit
rotations and CNOT gates.

The standard FABLE circuit acts on $2n+1$ qubits and requires
$O(N^2)$ gates for a general dense matrix. With all transformed
angles retained, its all-zero ancilla block is $A/N$.
Discarding sufficiently small transformed angles reduces the
gate count and introduces a block-encoding error. If the
Hamiltonian is rescaled as $A=H/s_{\mathrm{ent}}$ to satisfy
the entrywise bound, the block-encoding normalization for
$H$ is $\alpha_{\mathrm{FABLE}}=N s_{\mathrm{ent}}$.
\paragraph{Linear Combination of Unitaries}
The Fast One-Qubit-Controlled Select LCU (FOQCS-LCU)~\cite{DellaChiara2025}
provides a block-encoding construction for an $n$-qubit operator expressed as
a Pauli decomposition,
\begin{equation}
A=\sum_{m=0}^{M-1}\alpha_m\Sigma_m ,
\end{equation}
where identical Pauli strings are assumed to have been combined. The
construction employs the check-matrix representation, in which each Pauli
string is specified by two $n$-bit strings, $i^{(m)}$ and $j^{(m)}$, describing
its $X$- and $Z$-components,
\begin{equation}
\Sigma_m=
\bigotimes_{\ell=0}^{n-1}
(-i)^{i^{(m)}_\ell j^{(m)}_\ell}
Z^{j^{(m)}_\ell}X^{i^{(m)}_\ell}.
\end{equation}
Absorbing the associated phase factors into the coefficients gives
\begin{equation}
\tilde{\alpha}_m=
(-i)^{\sum_{\ell}i^{(m)}_\ell j^{(m)}_\ell}\alpha_m ,
\end{equation}
and hence
\begin{equation}
A=
\sum_m\tilde{\alpha}_m
\bigotimes_{\ell=0}^{n-1}
Z^{j^{(m)}_\ell}X^{i^{(m)}_\ell},
\qquad
\lambda=\sum_m|\alpha_m|.
\end{equation}
Since the phase transformation leaves the coefficient magnitudes unchanged,
$|\tilde{\alpha}_m|=|\alpha_m|$, the LCU normalization $\lambda$ is preserved.

For each coefficient, choose a complex amplitude $\beta_m$ satisfying  $\beta_m^2=\tilde{\alpha}_m $.

The binary labels $i^{(m)}$ and $j^{(m)}$ are encoded in two $n$-qubit ancilla
registers through state-preparation oracles $P_R$ and $P_L$,
\begin{align}
P_R\ket{0}^{\otimes 2n}
&=
\frac{1}{\sqrt{\lambda}}
\sum_m
\beta_m\,
\ket{i^{(m)}}\ket{j^{(m)}},\\
P_L\ket{0}^{\otimes 2n}
&=
\frac{1}{\sqrt{\lambda}}
\sum_m
\beta_m^{*}\,
\ket{i^{(m)}}\ket{j^{(m)}} .
\end{align}
The SELECT oracle consists of a layer of $n$ CNOT gates controlled by the
$i_\ell$ register, followed by a layer of $n$ CZ gates controlled by the
$j_\ell$ register, with the corresponding gates acting on the $\ell$th system
qubit. Since the gates within each layer are mutually parallelizable, SELECT
has logical depth two before hardware compilation and contains no multi-controlled operations.

The complete block-encoding unitary,
\begin{equation}
U=
(P_L^\dagger\otimes I)\,
\mathrm{SELECT}\,
(P_R\otimes I),
\end{equation}
acts on $2n$ ancilla qubits and $n$ system qubits and satisfies
\begin{equation}
\big(\bra{0}^{\otimes 2n}\otimes I\big)
U
\big(\ket{0}^{\otimes 2n}\otimes I\big)
=
\frac{A}{\lambda}.
\end{equation}
The general FOQCS construction requires \(2n\) check-register ancillas, compared with \(\lceil\log_2 M\rceil\) selection qubits in conventional index-based LCU. Although SELECT has two logical two-qubit layers under all-to-all connectivity, the overall circuit complexity depends on the state-preparation unitaries \(P_L\) and \(P_R\). 

\paragraph{Block-encoding via state-preparation unitaries}

The state-preparation-based block encoding constructs the encoded matrix from overlaps between quantum states. Let $U_L$ and $U_R$ be unitaries acting on an $a$-qubit ancilla register and an $n$-qubit index register, such that
\begin{equation}
    U_L\,\ket{0^a}\ket{i} = \ket{\psi_i}, \qquad
    U_R\,\ket{0^a}\ket{j} = \ket{\phi_j},
\end{equation}
for $i,j \in \{0,\dots,2^n-1\}$. The product $U_A = U_L^{\dagger} U_R$ then has matrix elements
\begin{equation}
    \big(\bra{0^a}\bra{i}\big)\, U_A \,\big(\ket{0^a}\ket{j}\big) = \braket{\psi_i}{\phi_j}.
\end{equation}
Hence, if the states are prepared such that $\braket{\psi_i}{\phi_j} = A_{ij}/\alpha$, then
\begin{equation}
    \big(\bra{0^a} \otimes I\big)\, U_A \,\big(\ket{0^a} \otimes I\big) = \frac{A}{\alpha},
\end{equation}
and $U_A$ is an exact $(\alpha, a, 0)$-block encoding of $A$. The circuit complexity is determined by the cost of implementing the two state-preparation unitaries $U_L$ and $U_R$.

\subsection{Hermitian formulation of the linearized Vlasov--Maxwell system}

The collisionless electron distribution $f(\mathbf x,\mathbf v,t)$ obeys
\begin{equation}
\partial_t f+\mathbf v\cdot\nabla_x f
-\frac{e}{m}(\mathbf E+\mathbf v\times\mathbf B)
 \cdot\nabla_v f=0,
\end{equation}
where $-e$ and $m$ are the electron charge and mass, and the ions
form an immobile neutralizing background. We linearize about a
homogeneous, isotropic Maxwellian $f_{\mathrm M}$ by writing
$f=f_{\mathrm M}+f_1$, $\mathbf E=\mathbf E_1$, and
$\mathbf B=\mathbf B_0+\mathbf B_1$, with $\mathbf B_0$ uniform
and static. Since $\nabla_v f_{\mathrm M}$ is parallel to
$\mathbf v$, the term
$(\mathbf v\times\mathbf B_1)\cdot\nabla_v f_{\mathrm M}$
vanishes. The background field $\mathbf B_0$ acts on the
distribution perturbation through the Lorentz term.

\textit{Fourier transformation and normalization.}
For a single spatial Fourier mode, we substitute
\[
(f_1,\mathbf E_1,\mathbf B_1)
=(\widetilde f,\widetilde{\mathbf E},\widetilde{\mathbf B}_1)
e^{i\mathbf k\cdot\mathbf x}.
\]
Thus $\nabla_x\mapsto i\mathbf k$ and
$\nabla_x\times\mapsto i\mathbf k\times$, while $\nabla_v$
continues to act on the velocity dependence of $\widetilde f$.
We introduce the dimensionless variables
\begin{align*}
\hat t&=\omega_{pe}t, &
\hat{\mathbf k}&=\lambda_{De}\mathbf k, &
\hat{\mathbf v}&=\mathbf v/v_{\mathrm{th}},\\
\hat f&=v_{\mathrm{th}}^3f/n_e, &
\hat{\mathbf E}&=\mathbf E/E_*, &
\hat{\mathbf B}&=c\mathbf B/E_*,
\end{align*}
where $\omega_{pe}$ is the electron plasma frequency,
$\lambda_{De}$ is the Debye length, $n_e$ is the equilibrium
electron density, $v_{\mathrm{th}}=\lambda_{De}\omega_{pe}$,
and $E_*=m\omega_{pe}v_{\mathrm{th}}/e$. With $c_n=c/v_{\mathrm{th}}$
and hats suppressed, the perturbation equations are
\cite{engel2021vlasov}
\begin{align}
\partial_t\widetilde f
&=-i(\mathbf k\cdot\mathbf v)\widetilde f
  -f_{\mathrm M}\mathbf v\cdot\widetilde{\mathbf E}
  \nonumber\\
&\quad+\frac{1}{c_n}
 (\mathbf v\times\mathbf B_0)\cdot\nabla_v\widetilde f,
\label{eq:vlasov_fourier}\\
\partial_t\widetilde{\mathbf E}
&=ic_n\mathbf k\times\widetilde{\mathbf B}_1
  +\sum_j \Delta V_v v_j\tilde{f}_j\label{eq:ampere_fourier}\\
\partial_t\widetilde{\mathbf B}_1
&=-ic_n\mathbf k\times\widetilde{\mathbf E}.
\label{eq:faraday_fourier}
\end{align}

\textit{Rescaling the distribution.}
On a uniform velocity grid with cell volume $\Delta V_v$, define
$\widetilde f_j=\widetilde f(\mathbf v_j,t)$ and
\cite{engel2021vlasov,toyoizumi2024qsvtHS}
\begin{equation}
F_j=i\sqrt{\frac{\Delta V_v}{f_{\mathrm M}(\mathbf v_j)}}
       \,\widetilde f_j,\qquad
\mu_j=\sqrt{\Delta V_v f_{\mathrm M}(\mathbf v_j)}.
\label{eq:maxwellian_rescaling}
\end{equation}
This rescaling gives the electric source
$-i\mu_j\mathbf v_j\cdot\widetilde{\mathbf E}$ in $\dot F_j$.
In Eq.~\eqref{eq:ampere_fourier}, the inverse substitution gives
\[
\sum_j\Delta V_v\,\mathbf v_j\widetilde f_j
=-i\sum_j\mu_j\mathbf v_jF_j.
\]
Hence $\mu_jv_{p,j}$ is the same real coupling coefficient in
both directions between $F_j$ and the field component $E_p$.
The magnetic rotation term retains its form because
$(\mathbf v\times\mathbf B_0)\cdot\nabla_v f_{\mathrm M}=0$.

Let $\Psi=(\mathbf F,\widetilde{\mathbf E},
\widetilde{\mathbf B}_1)^{\mathsf T}$, where $\mathbf F$
collects the velocity-grid amplitudes. We can write the complete Hamiltonian as:
\begin{equation}
i\frac{d\Psi}{dt}=H\Psi,\qquad
H=H_{\mathrm v}+H_{\mathrm c}+H_{\mathrm{EM}}.
\label{schro}
\end{equation}

\textit{Velocity dynamics, $H_{\mathrm v}$.}
Free streaming changes the phase of each $F_j$ at a rate set
by $S_{jj}=\mathbf k\cdot\mathbf v_j$. The background magnetic field
couples neighboring velocity points through
\[
M=\frac{i}{c_n}\sum_{p=x,y,z} A_pD_p,\qquad
(A_p)_{jj}=(\mathbf v_j\times\mathbf B_0)_p.
\]
Here $A_p$ is diagonal, and $D_p$ is the centered first-difference
matrix along $v_p$, with out-of-grid neighbors omitted. The entries
of $A_p$ are independent of $v_p$, so $A_p$ commutes with $D_p$.
Since $D_p^{\mathsf T}=-D_p$, the factor $i$ makes $M$ Hermitian.
Together these terms give $H_{\mathrm v}=\operatorname{diag}(S+M,0,0)$.

\textit{Distribution--field coupling, $H_{\mathrm c}$.}
The electric field drives the distribution, and the electron
current feeds back into the electric field. The corresponding
blocks are
\[
H_{\mathrm c}=
\begin{pmatrix}
0&G&0\\
G^{\mathsf T}&0&0\\
0&0&0
\end{pmatrix},
\qquad G_{jp}=\mu_jv_{p,j}.
\]

\textit{Maxwell evolution, $H_{\mathrm{EM}}$.}
The curl terms couple the electric and magnetic perturbations
through the cross-product matrix
\[
K=\begin{pmatrix}
0&-k_z&k_y\\
k_z&0&-k_x\\
-k_y&k_x&0
\end{pmatrix}.
\]
This matrix represents the cross products, $K\tilde{\mathbf{E}}=\mathbf{k} \times \tilde{\mathbf{E}}$ and $K\tilde{\mathbf{B}}_1=\mathbf{k} \times \tilde{\mathbf{B}}_1$
Multiplying Eqs.~\eqref{eq:ampere_fourier} and
\eqref{eq:faraday_fourier} by $i$ gives the field blocks
$-c_nK$ and $c_nK$, respectively. Since $K^{\mathsf T}=-K$,
these blocks are transposes of one another. The full matrix is
\[
H=\begin{pmatrix}
S+M&G&0\\
G^{\mathsf T}&0&-c_nK\\
0&c_nK&0
\end{pmatrix},
\qquad H^\dagger=H.
\]

\textit{Planar magnetized model.}
We choose $\mathbf k=(k_x,k_y,0)$ and
$\mathbf B_0=B_0\hat{\mathbf z}$. For a perturbation even in $v_z$
with $E_z=B_{1x}=B_{1y}=0$ initially, the out-of-plane current
vanishes and the retained fields are $(E_x,E_y,B_z)$, where $B_z$
is the magnetic perturbation. Integrating over $v_z$ leaves a
two-dimensional velocity grid with cell area
$\Delta V_v=\Delta v_x\Delta v_y$. The signs of the magnetic
and Maxwell terms follow from
\begin{align*}
\mathbf v\times\mathbf B_0&=B_0(v_y,-v_x,0),\\
\mathbf k\times\widetilde{\mathbf B}_1&=(k_y,-k_x,0)B_z,\\
(\mathbf k\times\widetilde{\mathbf E})_z&=k_xE_y-k_yE_x.
\end{align*}
In the basis $(\mathbf F,E_x,E_y,B_z)^{\mathsf T}$, this gives
\begin{equation}
H_{\mathrm M}=
\begin{pmatrix}
S+M&\mathbf g_x&\mathbf g_y&0\\
\mathbf g_x^{\mathsf T}&0&0&-c_nk_y\\
\mathbf g_y^{\mathsf T}&0&0&c_nk_x\\
0&-c_nk_y&c_nk_x&0
\end{pmatrix},
\label{eq:planar_hamiltonian}
\end{equation}
where
\begin{align}
S_{jj}&=k_xv_{x,j}+k_yv_{y,j},\\
M&=\frac{iB_0}{c_n}(V_yD_x-V_xD_y),\\
(\mathbf g_x)_j&=\mu_jv_{x,j},\qquad
(\mathbf g_y)_j=\mu_jv_{y,j},
\end{align}
and $V_p=\operatorname{diag}_j(v_{p,j})$, $p\in\{x,y,z\}$.

\textit{Electrostatic limit.}
For a fixed nonzero wave vector \(\mathbf k\), we consider the one-dimensional Vlasov–Poisson model with zero background magnetic field and zero magnetic perturbation. The velocity coordinate \(u\) and the electric field \(E_\parallel\) are taken along \(\mathbf k\). The initial field satisfies Gauss’s law. Discretizing \(u\) gives the Hamiltonian \(H_{\mathrm{ES}}\).
\begin{equation}
H_{\mathrm{ES}}=
\begin{pmatrix}
S&\mathbf g\\
\mathbf g^{\mathsf T}&0
\end{pmatrix},
\label{eq:electrostatic_hamiltonian}
\end{equation}
where $k=|\mathbf k|$, $f_{\mathrm M}^{(1)}$ is the
one-dimensional Maxwellian, and
\begin{equation}
S_{j\ell}=ku_j\delta_{j\ell},\qquad
(\mathbf g)_j=u_j\sqrt{\Delta u\,f_{\mathrm M}^{(1)}(u_j)}.
\end{equation}
For either Hamiltonian, the solution of Eq. (\ref{schro}) is
\[
\Psi(t)=e^{-iHt}\Psi(0),
\qquad H\in\{H_{\mathrm M},H_{\mathrm{ES}}\}.
\]
We therefore use QSVT to approximate the propagator \(e^{-iH t}\).

\subsection{Quantum singular value transformation}

\begin{figure}[t]
  \centering
  \includegraphics[width=\columnwidth]{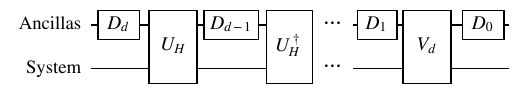}
  \caption{Degree-$d$ QSVT sequence in circuit order, read from left
  to right. The ancilla phase gates are $D_j=e^{i\phi_j\Pi}$, with the
  identity on the system implicit. The block-encoding calls alternate
  between $U_H$ and $U_H^\dagger$. The final call $V_d$ is $U_H$
  for odd $d$ and $U_H^\dagger$ for even $d$.}
  \label{fig:general-qsvt-circuit}
\end{figure}

Let $H$ be a Hermitian Hamiltonian and $U_H$ an
$(\alpha,a,0)$-block encoding of $H$, so that
\begin{equation}
(\langle 0^a|\otimes I)U_H(|0^a\rangle\otimes I)
=\frac{H}{\alpha}.
\end{equation}
Define the reflection about the all-zero ancilla subspace by
$\Pi=2(|0^a\rangle\langle 0^a|\otimes I)-I$. For a
degree-$d$ transformation, the ordered phases
$\Phi=(\phi_0,\ldots,\phi_d)\in\mathbb{R}^{d+1}$, computed classically \cite{Haah2019,Chao2020}, define the
alternating phase sequence \cite{gilyen2019qsvt,toyoizumi2024qsvtHS}
\begin{equation}
\label{eq:qsvt-phase-sequence}
U_\Phi =
\begin{cases}
e^{i\phi_0\Pi} U_H e^{i\phi_1\Pi}
\displaystyle\prod_{k=1}^{(d-1)/2}
\left(U_H^\dagger e^{i\phi_{2k}\Pi}
U_H e^{i\phi_{2k+1}\Pi}\right),
 \\[6pt]
e^{i\phi_0\Pi}
\displaystyle\prod_{k=1}^{d/2}
\left(U_H^\dagger e^{i\phi_{2k-1}\Pi}
U_H e^{i\phi_{2k}\Pi}\right)
.
\end{cases}
\end{equation}
where the first and second expressions correspond to odd and even \(d\), respectively. Figure \ref{fig:general-qsvt-circuit} shows the alternating sequence.

\paragraph{Hamiltonian simulation}

For an evolution time $t>0$, we set $\tau=\alpha t$.
The target function satisfies
\begin{equation}
e^{-i\tau x}=\cos(\tau x)-i\sin(\tau x).
\end{equation}
Since the cosine and sine have opposite parity, we approximate them
separately using the Jacobi--Anger expansions
\begin{align}
\cos(\tau x)
&=J_0(\tau)+2\sum_{k=1}^{\infty}
(-1)^k J_{2k}(\tau)T_{2k}(x), \\
\sin(\tau x)
&=2\sum_{k=0}^{\infty}
(-1)^k J_{2k+1}(\tau)T_{2k+1}(x),
\end{align}
where $J_j$ and $T_j$ are the Bessel and Chebyshev functions
of the first kind, respectively. Retaining terms through $k=R$
gives the even polynomial $P_{\cos}$ of degree $2R$ and the
odd polynomial $P_{\sin}$ of degree $2R+1$. A truncation
order sufficient to achieve a uniform error
$\epsilon_{\mathrm{tri}}$ on $[-1,1]$ scales as
\begin{equation}
R=O\!\left(
\tau+
\frac{\log(1/\epsilon_{\mathrm{tri}})}
{\log\!\left(e+\log(1/\epsilon_{\mathrm{tri}})/\tau\right)}
\right).
\end{equation}
Since the truncated polynomials are bounded in magnitude by
$1+\epsilon_{\mathrm{tri}}$ on this interval, we rescale them as
\begin{equation}
\widetilde P_{\cos}=\kappa P_{\cos},\qquad
\widetilde P_{\sin}=\kappa P_{\sin},\qquad
\kappa=(1+\epsilon_{\mathrm{tri}})^{-1}.
\end{equation}

Each rescaled polynomial is real, has definite parity, and
is bounded in magnitude by one on $[-1,1]$. For either target
polynomial $P$, the phases are computed classically so that
the projected block of $U_\Phi$ encodes a polynomial $Q$
whose real part is $P$. Reversing all phase signs in
Eq.~\eqref{eq:qsvt-phase-sequence} gives the conjugate
polynomial. Following Toyoizumi \textit{et al.}\
\cite{toyoizumi2024qsvtHS}, we use one additional ancilla to
coherently average the two phase sequences. The resulting
projected system block is
\begin{equation}
(\langle 0^a|\otimes I)
\frac{U_\Phi+U_{-\Phi}}{2}
(|0^a\rangle\otimes I)
=
P^{(\mathrm{SV})}(H/\alpha)
=
P(H/\alpha),
\end{equation}
where the final equality follows from the Hermiticity of $H$
and the definite parity of $P$.

A second additional ancilla combines the cosine and sine
branches with relative phase $-i$. The resulting unitary
$U_{\exp}$ has the all-zero ancilla block
\begin{align}
B
&=(\langle 0^{a+2}|\otimes I)
U_{\exp}(|0^{a+2}\rangle\otimes I) \nonumber\\
&=\frac{1}{2}\left[
\widetilde P_{\cos}(H/\alpha)
-i\widetilde P_{\sin}(H/\alpha)
\right].
\end{align}
The trigonometric approximation gives
\begin{equation}
\left\|B-\frac{\kappa}{2}e^{-iHt}\right\|
\leq \kappa\epsilon_{\mathrm{tri}},
\end{equation}
where $\|\cdot\|$ denotes the operator norm
\cite{toyoizumi2024qsvtHS}. In the shared implementation of \(U_{\exp}\), the phase gate
\(S_2(\phi_j^{(c)},\phi_j^{(s)})\) uses the branch ancilla \(c\)
to select the cosine phase for \(c=0\) and the sine phase for
\(c=1\), following Ref.~\cite{toyoizumi2024qsvtHS}.

\begin{figure}[t]
  \centering
  \includegraphics[width=\columnwidth]{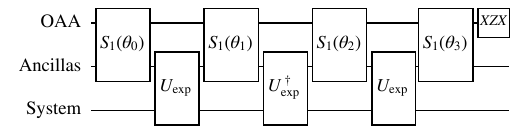}
  \caption{Degree-three OAA circuit, read from left to right.
  The gates $S_1(\theta_j)$ apply phases about the all-zero state of the
  OAA qubit and the $a+2$ ancillas of $U_{\exp}$.
  The phases are $\theta_0=-3\pi/2$ and
  $\theta_1=\theta_2=\theta_3=\pi/2$.
  The final $XZX$ gate corrects the sign in the all-zero ancilla block.}
  \label{fig:oaa-circuit}
\end{figure}

The all-zero ancilla block of $U_{\exp}$ approximates
$(\kappa/2)e^{-iHt}$, where $\kappa/2 \approx 1/2$.
We amplify this block using degree-three oblivious
amplitude amplification \cite{toyoizumi2024qsvtHS}, which uses
two applications of $U_{\exp}$ and one of
$U_{\exp}^{\dagger}$. The amplification is governed by
\begin{equation}
T_3(x)=4x^3-3x, \qquad T_3(1/2)=-1.
\end{equation}
Thus, an ideal input block $e^{-iHt}/2$ is transformed
to $-e^{-iHt}$. A final $XZX$ operation on the OAA
ancilla corrects this sign in the all-zero ancilla block,
yielding $e^{-iHt}$ with error 
$\epsilon_{\mathrm{HS}}\leq 9\epsilon_{\mathrm{tri}}$
\cite{toyoizumi2024qsvtHS}.
Figure \ref{fig:oaa-circuit} shows the OAA circuit.
The shared cosine and sine circuit uses $2R+1$ block-encoding
queries, counting the final controlled call as one query.
OAA uses two applications of $U_{\exp}$ and one of
$U_{\exp}^{\dagger}$, giving $3(2R+1)$ block-encoding
queries per evolution step. Taking
$\epsilon_{\mathrm{tri}}=\epsilon/9$ gives the query
complexity
\begin{equation}
Q_{\mathrm{HS}}
=O\!\left(
\alpha t+
\frac{\log(1/\epsilon)}
{\log\!\left(e+\log(1/\epsilon)/(\alpha t)\right)}
\right)
\end{equation}
In the stepwise
simulations below, we set $t=\Delta t$, and $\epsilon$ denote the target error for one application of the evolution circuit.

\section{Block-encoding Strategy and simulation}
\label{sec3}

We consider the Hamiltonian introduced in Sec. \ref{sec2} expressed in the form $i\frac{d\psi}{dt}=H\psi$. For the 1D electrostatic case $N_v$ denotes the number of velocity-grid points. The physical state vector contains $N_v$ velocity amplitudes and one electric-field component, giving a physical dimension of $N_v+1.$ For the 2D magnetized case, $N_v$ denotes the number of grid points along each velocity axis. The physical state contains $N_v^2$ velocity amplitudes and three field components $(E_x, E_y ,B_z)$, giving a physical dimension of $N_v^2+3$.

 
For each system, we construct and compile the block-encoding circuits, characterized by their normalization factors $\alpha_m$ and ancilla requirements $a_m$, where $m$ labels the encoding method. These circuits are used to evaluate the implementation resources and perform QSVT-based time evolution.
\subsection{Block-encoding methods}

\subsubsection{QROM-style Block encoding}

\paragraph{Electrostatic case}
We encode the velocity grid in the first $N_v$ basis
states of an $n$-qubit system register and assign the
electric field to the final state $|E\rangle=|N_v\rangle$,
so that $N=N_v+1=2^n$. Following
Refs.~\cite{engel2021vlasov, toyoizumi2024qsvtHS}, we construct  block-encoding, 
\begin{equation}
U_{\mathrm{QROM}}^{(\mathrm{ES})}
=U_{\mathrm{row}}^\dagger U_{\mathrm{col}}.
\end{equation}
The $(i,j)$ element of its all-zero ancilla block is
the inner product of the joint states prepared by
$U_{\mathrm{row}}$ from $|0^4,i\rangle$ and by
$U_{\mathrm{col}}$ from $|0^4,j\rangle$.

The two preparations use the same coefficient tables,
\begin{equation}
d_j=\sqrt{\frac{u_j}{u_{\max}}},
\qquad
b_j=\sqrt{\frac{u_j f_{\mathrm M}^{(1)}(u_j)}{G}},
\end{equation}
where $u_{\max}=\max_j|u_j|$,
$G=\max_j|u_j f_{\mathrm M}^{(1)}(u_j)|$, and
$d_E=b_E=0$ at the field address. Uniformly controlled
$R_y$ rotations load the magnitudes, and phase gates
account for the imaginary square roots at negative
velocities. A velocity input retains its address, while
a field input prepares a uniform superposition over all
$N$ addresses. For velocity inputs, a constant
$R_y(2\arccos c)$ rotation prepares the ancilla state
$c|0\rangle+\sqrt{1-c^2}|1\rangle$. Matching the streaming
and coupling terms to a common scale gives
\begin{equation}
c^2=\frac{2}{1+\sqrt{1+4/\Gamma}},
\qquad \alpha_{\mathrm{ES}}=\frac{k u_{\max}}{c^2},
\end{equation}
where $\Gamma=k^2u_{\max}/(N\Delta u\,G)$ and
$\mathcal B(U_{\mathrm{QROM}}^{(\mathrm{ES})})
=H_{\mathrm{ES}}/\alpha_{\mathrm{ES}}$.
The four-ancilla circuit uses explicit lookup rotations
synthesized from classically computed angles, without
assuming QRAM. Appendix~\ref{app:qrom-electrostatic} gives the circuit and
normalization derivation.

\paragraph{Magnetized case}We construct a structured lookup-assisted LCU-based block encoding of the discretized magnetized Vlasov Hamiltonian by decomposing it into streaming, electric, magnetic, and Maxwell contributions,

\[
H=S+G_x+G_y+
\sum_{\nu=x,y}\sum_{r=0}^{1}M_{\nu,r}+W.
\]

Each component \(C_\ell\) is encoded by a unitary \(U_\ell\) satisfying 
\(\mathcal{B}(U_\ell)=C_\ell/\alpha_\ell\), where \(\mathcal{B}(U)=(\langle0|\otimes I)U(|0\rangle\otimes I)\). The diagonal streaming coefficients is encoded through a coherent lookup of their normalized diagonal coefficients, \[
\mathcal{B}(U_S)
=\operatorname{diag}(s_j/\alpha_S),      \qquad\alpha_S=\max_j|s_j|.\]

For the electric couplings, the Maxwellian factorization \(|g_x\rangle\propto|u_x\rangle\otimes|h_y\rangle\) and \(|g_y\rangle\propto|h_x\rangle\otimes|u_y\rangle\), where \(u_\nu(v_\nu)=v_\nu e^{-v_\nu^2/4}\) and \(h_\nu(v_\nu)=e^{-v_\nu^2/4}\) permits independent one-dimensional state preparations using uniformly controlled \(R_y\) rotations and diagonal phase gates. Let \(P_p\) satisfy \(P_p|0^n\rangle=|g_p\rangle/\|g_p\|_2\) and \(P_p|e_p\rangle=|e_p\rangle\). With \(K_{e_p}=|0^n\rangle\langle e_p|+|e_p\rangle\langle0^n|\), an ancilla-assisted unitary dilation of \(K_{e_p}\), conjugated by \(P_p\), yields
\[
B(U_{G_p})=P_pK_{e_p}P_p^\dagger
=\frac{G_p}{\alpha_{G_p}},
\qquad \alpha_{G_p}=\|g_p\|_2.
\]

The magnetic finite-difference operators are partitioned into
parity-separated nearest-neighbor matchings $M_{\nu,r}$,
where $\nu\in\{x,y\}$ is the velocity-space direction
and $r\in\{0,1\}$ labels alternating edge parities.
These matchings are implemented through an ancilla-assisted
complex-amplitude lookup followed by a reversible
permutation $P_{\nu,r}$. The resulting block encoding is
\begin{equation*}
B(U_{\nu,r})
= P_{\nu,r}\operatorname{diag}
\bigl(a^{(\nu,r)}\bigr)
= \frac{M_{\nu,r}}{\alpha_{\nu,r}},
\end{equation*}
where
$a_j^{(\nu,r)}
= (M_{\nu,r})_{P_{\nu,r}(j),j}/\alpha_{\nu,r}$.
Here $P_{\nu,r}(j)$ denotes the matching partner
of the basis-state address $j$, with
$P_{\nu,r}|j\rangle=|P_{\nu,r}(j)\rangle$,
and $\alpha_{\nu,r}>0$ is chosen such that
$|a_j^{(\nu,r)}|\leq 1$.
Invalid boundary transitions are assigned zero
accepted amplitudes.

The Maxwell contribution is encoded using the transverse electric-field state

\[
|e_\perp\rangle =
\frac{-k_y|e_x\rangle+k_x|e_y\rangle}
{\sqrt{k_x^2+k_y^2}}.
\]

A unitary field rotation \(R\) is defined such that \(R|e_x\rangle=|e_\perp\rangle\) and \(R|b_z\rangle=|b_z\rangle\). Introducing the two-state coupling \(K_W=|e_x\rangle\langle b_z|+|b_z\rangle\langle e_x|\), the corresponding block encoding satisfies

\[
B(U_W)=RK_WR^\dagger=\frac{W}{\alpha_W},
\]

where \(\alpha_W=c_n\sqrt{k_x^2+k_y^2}\). The circuit implements the field rotation using an address-controlled \(R_y\) gate, together with an ancilla-assisted unitary dilation of \(K_W\).

The component block encodings are combined using a
weighted PREPARE--SELECT construction,
\begin{equation}
U_{\mathrm{QROM}}^{(M)}
=(\mathrm{PREP}^{\dagger}\otimes I)
\,\mathrm{SELECT}\,
(\mathrm{PREP}\otimes I),
\end{equation}
where
\begin{equation*}
\mathrm{PREP}|0^m\rangle
=\sum_{\ell}
\sqrt{\frac{\alpha_\ell}{\alpha_{\mathrm{QROM}}}}
|\ell\rangle,
\qquad
\\
\mathrm{SELECT}
=\sum_{\ell}|\ell\rangle\langle\ell|\otimes U_\ell,
\end{equation*}
with
$\alpha_{\mathrm{QROM}}=\sum_\ell\alpha_\ell$.
Each component is selected through a reversibly
computed label-equality condition, with the workspace
uncomputed after the corresponding unitary is applied.
Projection onto the joint-zero ancillary subspace yields
\begin{equation}
B(U_{\mathrm{QROM}}^{(M)})
=\frac{H}{\alpha_{\mathrm{QROM}}}.
\end{equation}
The construction contains up to eight components
and uses three label qubits, one local block-encoding
ancilla, and one reusable workspace qubit, giving
five ancillary qubits in total. Coefficient lookups
are synthesized using uniformly controlled rotations
and phase gates, without assuming QRAM access.
Further circuit details are provided in Appendix \ref{app:qrom-magnetized}.

\subsubsection{FOQCS--LCU}

We use the FOQCS--LCU framework of Ref.~\cite{DellaChiara2025}
with state preparations tailored to the Vlasov Hamiltonian.
Let $D=2^n$ be the dimension of the padded system register.
The binary masks $i$ and $j$ specify the qubits on which
$X^i=\bigotimes_t X^{i_t}$ and $Z^j=\bigotimes_t Z^{j_t}$ act,
respectively. Dot products between bit strings are evaluated
modulo two.

For the electrostatic Hamiltonian, the diagonal streaming operator
is expanded in the Walsh basis,
\begin{equation}
H_{\mathrm{ES}}
= \sum_j a_j Z^j
+ \sum_v g_v
  \left(\lvert v\rangle\langle F\rvert
       +\lvert F\rangle\langle v\rvert\right),
\end{equation}
where $v$ labels a velocity basis state and $F$ is the address
of the electric-field state. The Walsh coefficients $a_j$ are
computed classically. Their magnitudes determine the amplitudes in
the left and right state preparations, and their signs are included
in the right preparation. Each velocity--field coupling is assigned
the XOR mask $i_v=F\oplus v$. A reversible test of whether the
X mask is nonzero selects the off-diagonal branch. On that branch,
an ancilla $r$ is prepared in an equal superposition of the two
orientations, and the right preparation applies the phase
\begin{equation}
\operatorname{sgn}(g_v)
(-1)^{j\cdot F+r(i_v\cdot j)}.
\end{equation}
The two orientations interfere in the projected block, canceling
the terms with $i_v\cdot j=1$. The electrostatic normalization is
\begin{equation}
\alpha_F^{(\mathrm{ES})}
= \sum_j |a_j| + 2\sum_v |g_v|.
\end{equation}

For the magnetized Hamiltonian, we group the streaming and magnetic
derivative terms into components with a fixed X mask,
\begin{align}
C_i &= \operatorname{diag}(d_i)X^i
      = \sum_j w_{i,j} Z^j X^i, \\
d_i(a) &= (C_i)_{a,a\oplus i}, \\
w_{i,j} &= \frac{1}{D}
  \sum_{a=0}^{D-1}(-1)^{j\cdot a}d_i(a),
\qquad
\lambda_i = \sum_j |w_{i,j}|.
\end{align}
The streaming component has $i=0$. For the magnetic derivative,
the masks follow from the bits flipped by a binary carry between
neighboring grid points along either velocity coordinate. For each
nonzero component, the left and right preparations use amplitudes
of magnitude $\sqrt{|w_{i,j}|/\lambda_i}$. The right preparation
also includes the phase $e^{\mathrm{i}\arg w_{i,j}}$ through
address-conditioned phase gates. For the imaginary, antisymmetric
magnetic stencil, the Walsh coefficients vanish when $i\cdot j=0$.

The electric and Maxwell interactions are
\begin{align}
H_E &= \sum_a\sum_{\mu=x,y} g_{\mu,a}
  \left(\lvert a\rangle\langle E_\mu\rvert+\mathrm{H.c.}\right),\\
W &= -c_n k_y
  \left(\lvert E_x\rangle\langle B_z\rvert+\mathrm{H.c.}\right)
  \nonumber\\
  &\quad +c_n k_x
  \left(\lvert E_y\rangle\langle B_z\rvert+\mathrm{H.c.}\right),
\end{align}
where $a$ in the first sum runs over velocity addresses.
We use the same orientation interference as in the electrostatic
case. For a group of couplings with a common field address $e$,
let $h_{e,a}$ be the real coupling between $e$ and $a$.
For each mask $i=e\oplus a$, the right preparation applies
\begin{equation}
\chi_e(j,i,r)
= \operatorname{sgn}(h_{e,a})
  (-1)^{j\cdot e+r(i\cdot j)}.
\end{equation}
The two orientations cancel the terms with $i\cdot j=1$,
leaving the real symmetric couplings. Each group has normalization
$\lambda_e=2\sum_a |h_{e,a}|$.

For the magnetized construction, both preparations load component
label $\ell$ with amplitude $\sqrt{\lambda_\ell/\alpha_F}$,
where $\alpha_F=\sum_\ell\lambda_\ell$. Reversible label tests
control the corresponding component preparations. In both models,
SELECT implements $Z^jX^i$ by applying the CNOT for the X mask
before the CZ for the Z mask on each system qubit. The complete
block-encoding circuit is
\begin{equation}
U_F=P_L^\dagger\,\mathrm{SELECT}\,P_R,
\end{equation}
where $P_R$ and $P_L$ are the right and left preparations.
Projecting the ancillary registers onto their all-zero state
gives $H_{\mathrm{ES}}/\alpha_F^{(\mathrm{ES})}$ in the
electrostatic case and $H_{\mathrm{M}}/\alpha_F$ in the
magnetized case. Appendix~\ref{app:foqcs} gives the preparation
circuits and phase-gate decompositions.

We include the magnetized FOQCS--LCU construction in the
block-encoding resource comparison. The reported magnetized
time evolution uses structured QROM.

\paragraph*{Generic block-encoding baselines.}
We applied FABLE~\cite{camps2022fable} to the padded Hamiltonian
$H$ of dimension $D=2^n$. In both cases, the normalization was
$\alpha_{\mathrm{FABLE}}=D s_{\mathrm{ent}}$, where $s_{\mathrm{ent}}$
is the entrywise scaling factor. For the electrostatic case, we
used a zero compression threshold and added one ancilla to make
the FABLE unitary Hermitian for our QSVT-OAA circuit. This
construction averages the original block with its adjoint,
preserving $H/\alpha_{\mathrm{FABLE}}$. The electrostatic resource
counts in Fig.~3 include this construction, giving $2n+2$ qubits.
For the magnetized
resource benchmark, we used standard complex-valued FABLE
with $2n+1$ qubits and a rotation-angle compression threshold
of $10^{-8}$. At $N_v=32$, the theoretical upper bound on
the normalized block-encoding error due to compression is
$3.64\times10^{-4}$. Direct numerical validation at this
resolution was not performed due to computational resource
limitations. For the dense baseline, we
constructed the one-ancilla unitary dilation defined in Sec.~II\ A and
supplied the resulting unitary matrix to Qiskit for gate synthesis.

\subsection{Quantum Simulation}
\paragraph{Initialization and state preparation}
The initial conditions are specified in transformed variables entering the Hermitian evolution. A Maxwellian background $f_M(v)$ is taken and a perturbation $f_1=\epsilon_0f_M(v)$, where $\epsilon_0=0.1$ is mapped to $F_j(0)=i\epsilon_0\sqrt{\Delta V_v f_M(v_j)}$, where $\Delta V_v=\Delta v$ is the cell weight. The initial state vector is 
\[
\boldsymbol{\Psi}_0^{(\mathrm{ES})}
=
\bigl(
F_0(0),\ldots,F_{N_v-1}(0),E(0)
\bigr)^T,
\]
with
\[
E(0)
=
\frac{i\epsilon_0}{k}
\sum_{j=0}^{N_v-1}
f_M(v_j)\Delta v.
\]

For the magnetized system, $\Delta V_v=\Delta v_x \Delta v_y = \Delta v^2 $ for symmetric grid, and the initial vector is given by,
\[
\boldsymbol{\Psi}_0^{(\mathrm{M})}
=
\bigl(
F_{0}(0),\ldots,F_{N_v^2-1}(0),
E_x(0),E_y(0),B_z(0)
\bigr)^T.
\]

The initial electric field is chosen longitudinal to the wave vector,
\[
\mathbf{E}(0)
=
i\epsilon_0
\left[
\sum_j
f_M(\mathbf{v}_j)\Delta v^2
\right]
\frac{\mathbf{k}}{|\mathbf{k}|^2},
\]
while \(B_z(0)\) is specified independently of the background field \(B_0\). Separate simulations are performed for the chosen values of \(B_z(0)\) and \(B_0\).

After zero padding where required, both initial vectors are normalized as
\[
|\psi_0\rangle
=
\frac{1}{\eta}
\begin{pmatrix}
\boldsymbol{\Psi}_0\\
\mathbf{0}
\end{pmatrix},
\qquad
\eta=\|\boldsymbol{\Psi}_0\|_2,
\]
and the complete circuit input is
$
|0^{a_m^{HS}}\rangle_{\mathrm{anc}}
\otimes
|\psi_0\rangle_{\mathrm{sys}}.
$

The normalization factor \(\eta\) is retained for reconstruction of the physical observables. In both cases, the preparation circuit is synthesized explicitly and its compiled cost is accounted for separately from the block-encoding and QSVT--OAA resources; no ideal quantum-memory or polylogarithmic state-loading oracle is assumed.
\begin{figure*}[t]
    \centering
    \includegraphics[width=0.85\textwidth]{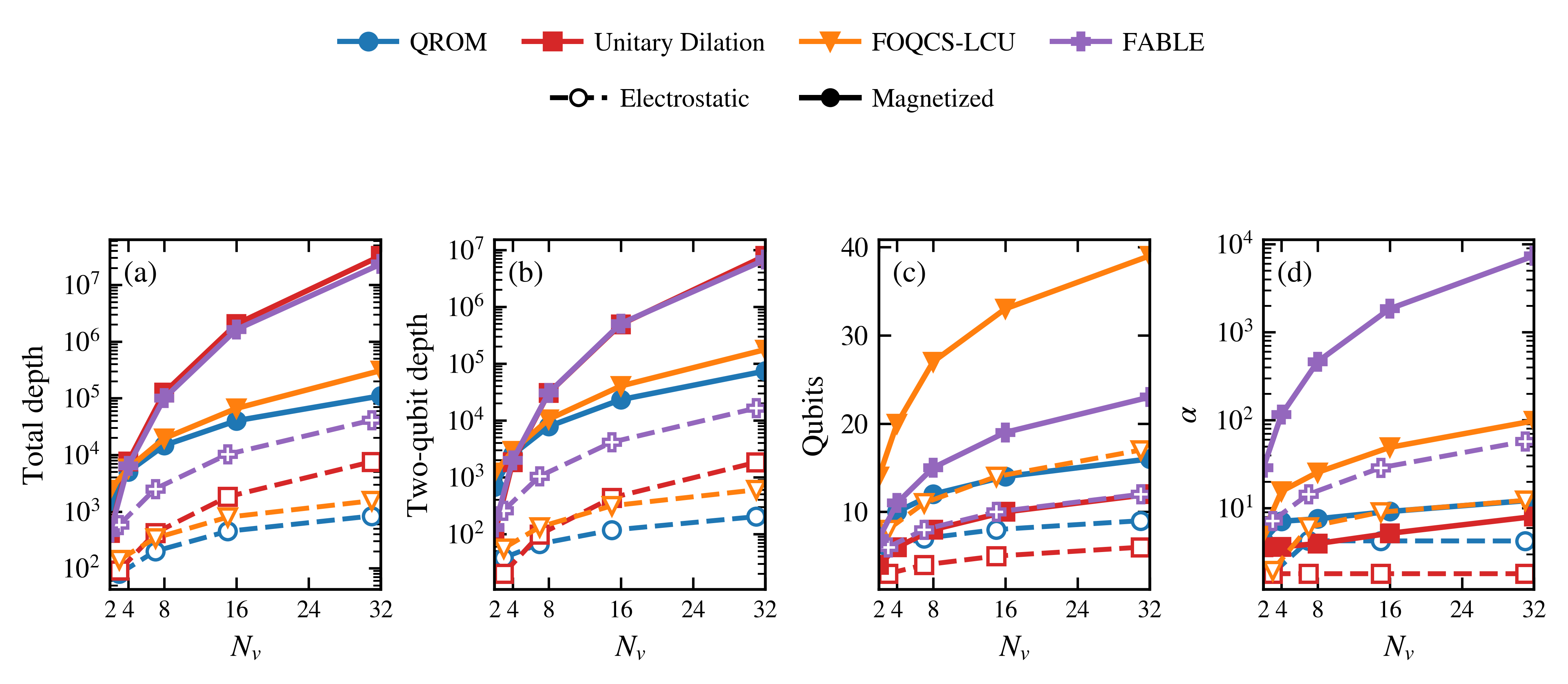}
    \caption{Resource scaling of the four block-encoding
    constructions for the electrostatic and magnetized Vlasov Hamiltonians as a function of the number of velocity-grid
    points $N_v$: (a) total circuit depth, (b) two-qubit
    gate depth, (c) total qubit requirement, and
    (d) block-encoding normalization factor $\alpha$.
    All circuit resources are evaluated after transpilation
    to the same elementary gate basis.}
    \label{fig:block_resource_scaling}
\end{figure*}
\paragraph{Time evolution}
For each method \(m\), we use the QSVT construction in
Fig. \ref{fig:general-qsvt-circuit} and the OAA circuit in
Fig. \ref{fig:oaa-circuit} to build the one-step unitary
\(U_{\mathrm{HS}}^{(m)}\).
 To simulate a physical time step \(\Delta t\), the QSVT construction uses the rescaled evolution parameter \(\tau_m=\alpha_m\Delta t\) and the normalized Hamiltonian is \(\widetilde H_m=H/\alpha_m\). Following  Sec. \ref{sec2}, QSVT and oblivious amplitude amplification are combined into a joint system–ancilla unitary \(U_{\mathrm{HS}}^{(m)}\), whose all-zero-ancilla block satisfies
\[
B_m=
(\langle 0^{a_m^{HS}}|_{\mathrm{anc}}\otimes I_S)
U_{\mathrm{HS}}^{(m)}
(|0^{a_m^{HS}}\rangle_{\mathrm{anc}}\otimes I_S)
\approx e^{-iH\Delta t},
\]
where \(a_m^{HS}=a_m+3\) is the total number of ancilla qubits and $a_m $ is the number of block-encoding ancillas.

At \(t_\ell=\ell\Delta t\), the simulated joint state is
\[
|\Psi_m(t_\ell)\rangle=
\left(U_{\mathrm{HS}}^{(m)}\right)^\ell
\left(|0^{a_m^{HS}}\rangle_{\mathrm{anc}}
\otimes|\psi_0\rangle_{\mathrm{sys}}\right).
\]

Since the ancillas are retained coherently between successive evolution steps, the projected block of the repeated joint unitary need not equal the corresponding power of the single-step projected block. The accuracy of the resulting time evolution is therefore assessed numerically against classical matrix exponentiation of the discretized Hamiltonian.

\paragraph{Measurement}
At each observation time $t_\ell$, we measure the system and
ancilla registers in the computational basis and retain the outcomes
for which all ancilla qubits are measured in zero. For the electrostatic case, $|E\rangle_{sys}=|N_v\rangle _{\mathrm{sys}}$, so the electric field contribution corresponds to the joint outcome $|0\rangle _{\mathrm{anc}}\otimes|N_v\rangle_{\mathrm{sys}}$. The conditional probability of measuring the electric-field basis state, given the all-zero ancilla outcome, is:
\begin{equation}
 P_E(t_l)=\Pr\!\left(|N_v\rangle_{\mathrm{sys}}\,\middle|\,|0^{a_m^{HS}}\rangle_{\mathrm{anc}}\right)\simeq\frac{N_E(t_l)}{N_0(t_l)}.
\end{equation}
where \(N_0(t_l)\) is the number of all-zero ancilla outcomes and \(N_E(t_l)\) is the subset for which the system register is measured in \(|N_v\rangle\). The corresponding physical field quantities are
\begin{equation}
|E(t_l)|^2
=
\eta^2 P_E(t_l),
\qquad
|E(t_l)|
=
\eta\sqrt{P_E(t_l)} .
\end{equation}

The same measurement procedure is followed for the magnetized system, where the field observables are extracted from the corresponding computational basis states.

\section{Results and Analysis}
\label{sec4}
\subsection{Block encoding resource analysis}
\paragraph*{Electrostatic case }

We investigate the circuit-level requirements of different block encoding methods as a function of the number of velocity-grid points $N_v$. Unitary dilation and FABLE are the reference constructions against which the QROM and FOQCS constructions are compared. For each discretization, the velocity domain is fixed at $v\in[-4.5,4.5]$ with $k=0.4$. The circuits for all the cases were transpiled using Qiskit 2.0.0
to the basis $\{R_z,\mathrm{SX},X,\mathrm{CX}\}$
at optimization level 1, assuming all-to-all
connectivity and a fixed transpiler seed of
$20260907$. The target QSVT approximation
tolerance was set to $\epsilon=10^{-4}$ per
time step. Figure \ref{fig:block_resource_scaling} compares the total circuit depth, two-qubit gate depth, qubit requirements, and normalization factors across different methods.

As shown in Fig. \ref{fig:block_resource_scaling} the QROM-style construction yeilds the most compact compiled circuit, achieving the lowest two-qubit gate depth. The qubit requirements for this method are also lower than those of the FOQCS-LCU and FABLE methods. The unitary dilation method requires only 6 qubits for $N_v=31$ but requires substantially higher gate-level cost. The FOQCS-LCU construction occupies an intermediate regime between the extremes with respect to the two-qubit gate depth but comes with higher qubit requirements. FABLE shows comparatively higher circuit cost as $N_v$ grows. 
In terms of normalization, unitary dilation yields the smallest normalization factor, while FABLE exhibits the largest. QROM lies between these extremes with smaller normalization than FOQCS-LCU. The larger normalization associated with FOQCS-LCU arises from the coefficient weights entering the LCU-based construction.

However, the circuit cost alone is not sufficient to determine the efficiency of the QSVT-based simulation . For method $m$, the encoded operator is $H/\alpha_m$, and the rescaled evolution time is $\tau_m =\alpha_m\Delta t$. The normalization factor therefore influences the QSVT polynomial degree and the number of block encoding queries. This introduces a second tradeoff that is not captured by circuit depth or gate counts alone.









\paragraph*{Magnetized case }
For the magnetized Vlasov system, introduction of the two-dimensional velocity grid increases the Hamiltonian dimension from $N_v+1$ in electrostatic case to $N_v^2+3$, where $N_v $ is the number of grid points along each velocity direction. The resource comparison is performed for $k_x=k_y=0.4$, $B_0=0.2$, and $v_x,v_y\in[-4.5,4.5]$. The magnetic finite-difference and the Maxwell couplings further increase the complexity of the block encoding construction.

The structured QROM separates the diagonal streaming, magnetic neighboring couplings, and field interactions, reducing the gate depth considerably as compared to other methods. Although FOQCS-LCU exploits an operator decomposition, its additional index and selection  registers increase the qubit requirements without providing an advantage over the structured QROM. 
 Direct and FABLE serve as baselines illustrating the cost of dense synthesis and large normalization. At $N_v=32$, Direct provides the smallest normalization, but incurs a two-qubit depth of $7.86\times10^6$. FABLE has a similar two-qubit gate depth but with substantially larger normalization, which further increases its QSVT requirements. The structured QROM combines a lower two-qubit depth with moderate normalization, providing a more favorable balance between oracle cost and normalization for the magnetized Hamiltonian.
 
 These results highlight the trade-off between circuit depth, qubit requirements, and block-encoding normalization. In particular, a smaller circuit depth does not necessarily imply a smaller register size. The reported results constitute finite-size circuit benchmarks and are not used to infer asymptotic scaling exponents.









\subsection{QSVT Hamiltonian simulation}
We employ the QSVT-based Hamiltonian simulation to investigate the time dynamics of the 
linearized 1D Vlasov-Poisson system and the magnetized Vlasov system with two-dimensional velocity grid. The electrostatic model exhibits Landau damping, the collisionless attenuation of plasma waves arising from the wave-particle interactions. We further examine the electric-field evolution and damping behavior in the presence of a background magnetic field. For both systems, the QSVT results are compared to the classical solutions to compare the accuracy of the algorithm.
\begin{figure}[]
    \centering
    \includegraphics[width=\columnwidth]{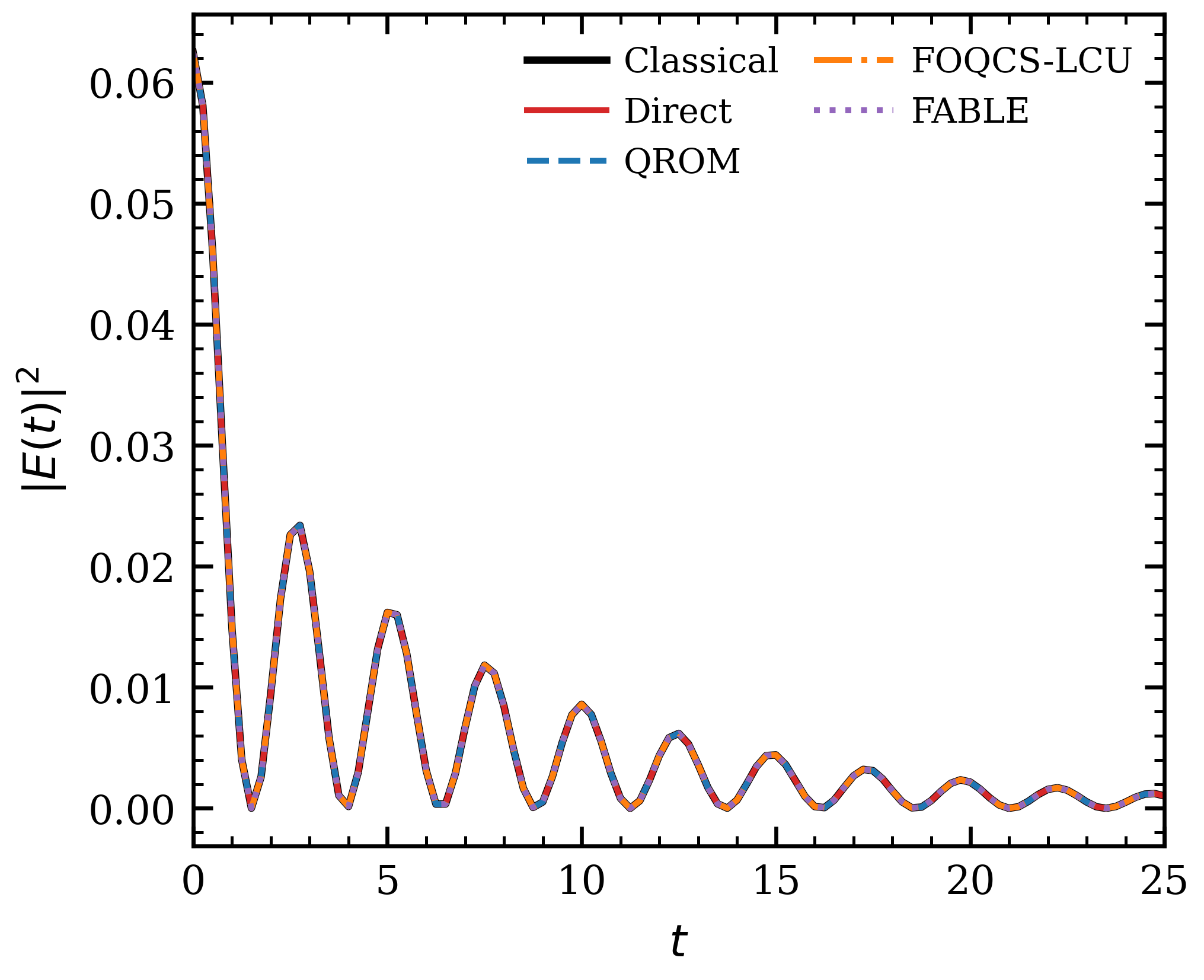}
    \caption{
Time evolution of the squared electric-field magnitude, $|E(t)|^2$,
for the electrostatic linearized $1D$ Vlasov-Poisson system in the
absence of an external magnetic field for $N_v=31$ velocity points over
$v\in[-4.5,4.5]$, with $\Delta v=0.3$, $k=0.4$, and
$\Delta t=0.25$. 
The decaying oscillatory envelope is consistent with
collisionless Landau damping through phase mixing.
}
    \label{fig:landau_dampinga}
\end{figure}

\begin{figure}[]
    \centering
    \includegraphics[width=\columnwidth]{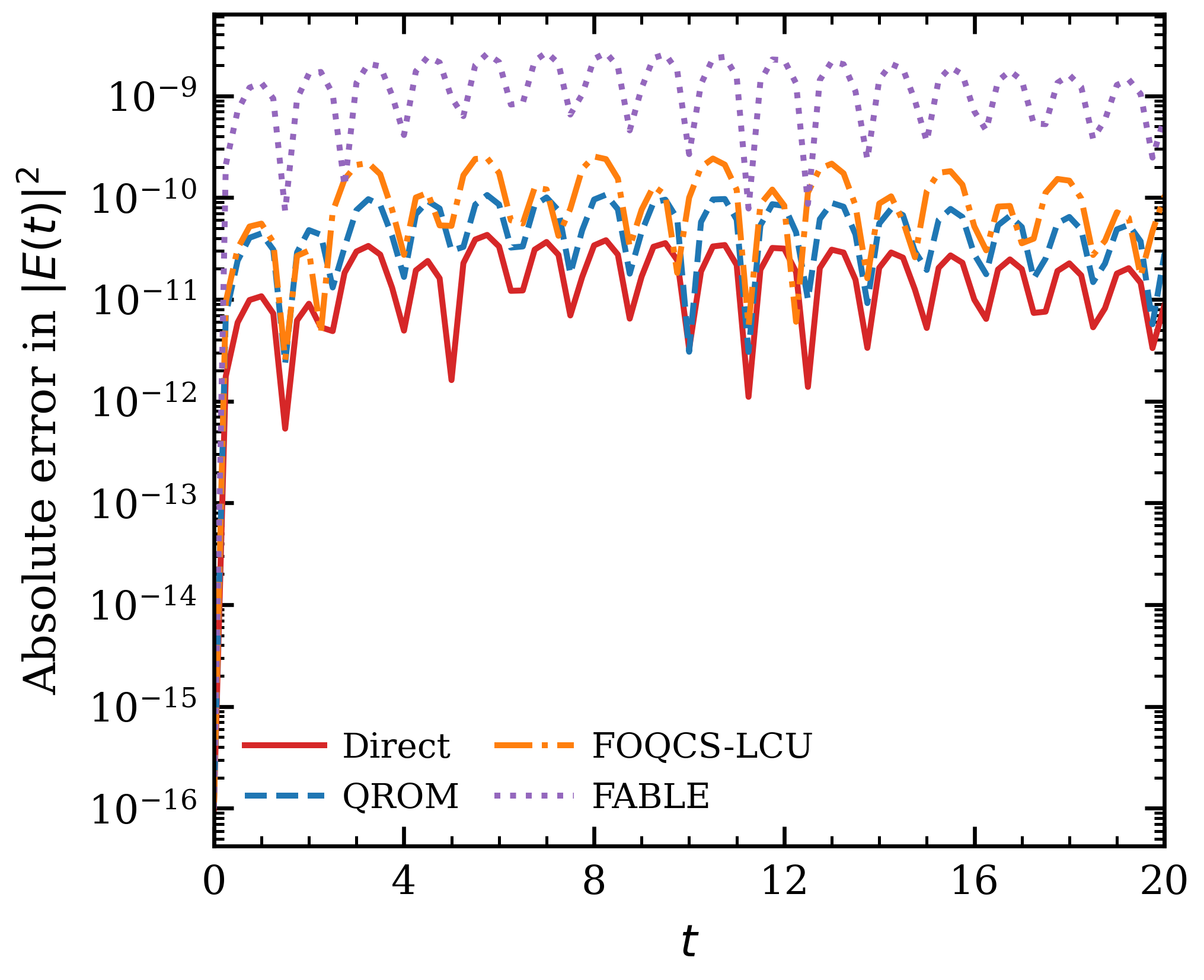}
    \caption{
Absolute error in the squared electric-field magnitude,
$\Delta_E(t)=
\left|\,|E_{\mathrm{QSVT/OAA}}(t)|^2
-|E_{\mathrm{ref}}(t)|^2\,\right|$,
for direct, QROM, fast FOQCS-LCU, and adapted FABLE block
encodings, relative to the classical matrix-exponential reference.
The curves represent deterministic errors evaluated from noiseless
circuit probabilities; finite-shot fluctuations are excluded. Simulation parameters are
the same as those specified in Fig.~\ref{fig:landau_dampinga}.
}
\label{fig:electric_field_absolute_error}
\end{figure}

\paragraph*{Electrostatic case}

\label{sec:electrostatic_qsvt_oaa}

We perform the QSVT-based time evolution of the linearized electrostatic Vlasov–Poisson system using direct unitary dilation, QROM, FOQCS-LCU, and FABLE block encodings. All four implementations are carried out under the same physical parameters and approximation tolerances. Figure \ref{fig:landau_dampinga} represents the electric field evolution using all four methods verifying that all the methods reproduce the characteristic damping behavior and are in close agreement with the classical solution over the simulated time interval.

The deterministic
error was quantified by the root-mean-square difference between
the simulated and reference values of $|E(t)|^2$ over the
observation times over $0\leq t\leq25$, with
$\Delta t=0.25$. 
The errors are calculated from
noiseless circuit probabilities and therefore exclude
finite-shot fluctuations.
The RMSE ranges from $1.96\times10^{-11}$ for the
direct method to $1.40\times10^{-9}$ for adapted FABLE, indicating that all four constructions reproduce electrostatic evolution with small deterministic errors.

Despite this agreement, the complete circuit resources differ substantially, as shown in Table~\ref{tab:block_encoding_comparison}.
Although the direct method requires the fewest QSVT queries, QROM achieves the lowest complete-step two-qubit depth, \(15\,713\), while maintaining an RMSE of \(5.48\times10^{-11}\). In comparison, unitary dilation and FABLE require two-qubit depth of 126,813 and 1,904,429, respectively.
This demonstrates that the number of block-encoding queries alone does not determine the overall simulation cost, which also depends on the depth of the individual block-encoding circuits. Therefore, the QROM construction provides a favorable balance between circuit resources and numerical accuracy for the electrostatic system.

\begin{table}[t]
\centering
\caption{Comparison of total block-encoding query counts
(including OAA), deterministic electric-field error, and
two-qubit circuit depth per evolution step for the four
block-encoding methods at $N_v=31$ and $\Delta t=0.25$.}
\label{tab:block_encoding_comparison}
\small
\setlength{\tabcolsep}{4pt}
\begin{tabular}{lccc}
\hline\hline
Method & \shortstack{Total\\queries}
       & \shortstack{RMSE in\\$|E(t)|^2$}
       & \shortstack{2Q depth\\per step} \\
\hline
Direct    & 21 & $1.96\times10^{-11}$ & 126813  \\
QROM      & 27 & $5.48\times10^{-11}$ & 15713   \\
FOQCS-LCU & 39 & $1.12\times10^{-10}$ & 111686  \\
FABLE     & 87 & $1.40\times10^{-9}$  & 1904429 \\
\hline\hline
\end{tabular}
\end{table}

\paragraph*{Magnetized case}
The uniform background magnetic field \(\mathbf{B}_0=B_0\hat{\mathbf{z}}\) enters the Hamiltonian through the velocity-space rotation induced by the Lorentz force, whereas \(b_z(0)\) specifies the initial magnetic perturbation in the amplitude-encoded state. The perturbation \(b_z(t)\) subsequently evolves self-consistently through its coupling to the electric field.

For the magnetized system, the QSVT time-evolution results presented here are obtained using the structured QROM block encoding. Although direct unitary dilation and FABLE were also successfully tested, the FOQCS-LCU implementation was computationally expensive and required substantially longer execution times. The structured QROM construction was therefore adopted for the reported time-evolution simulations, due to its lower circuit depth and moderate normalization.

\begin{figure}[]
    \centering
    \includegraphics[width=\columnwidth]
    {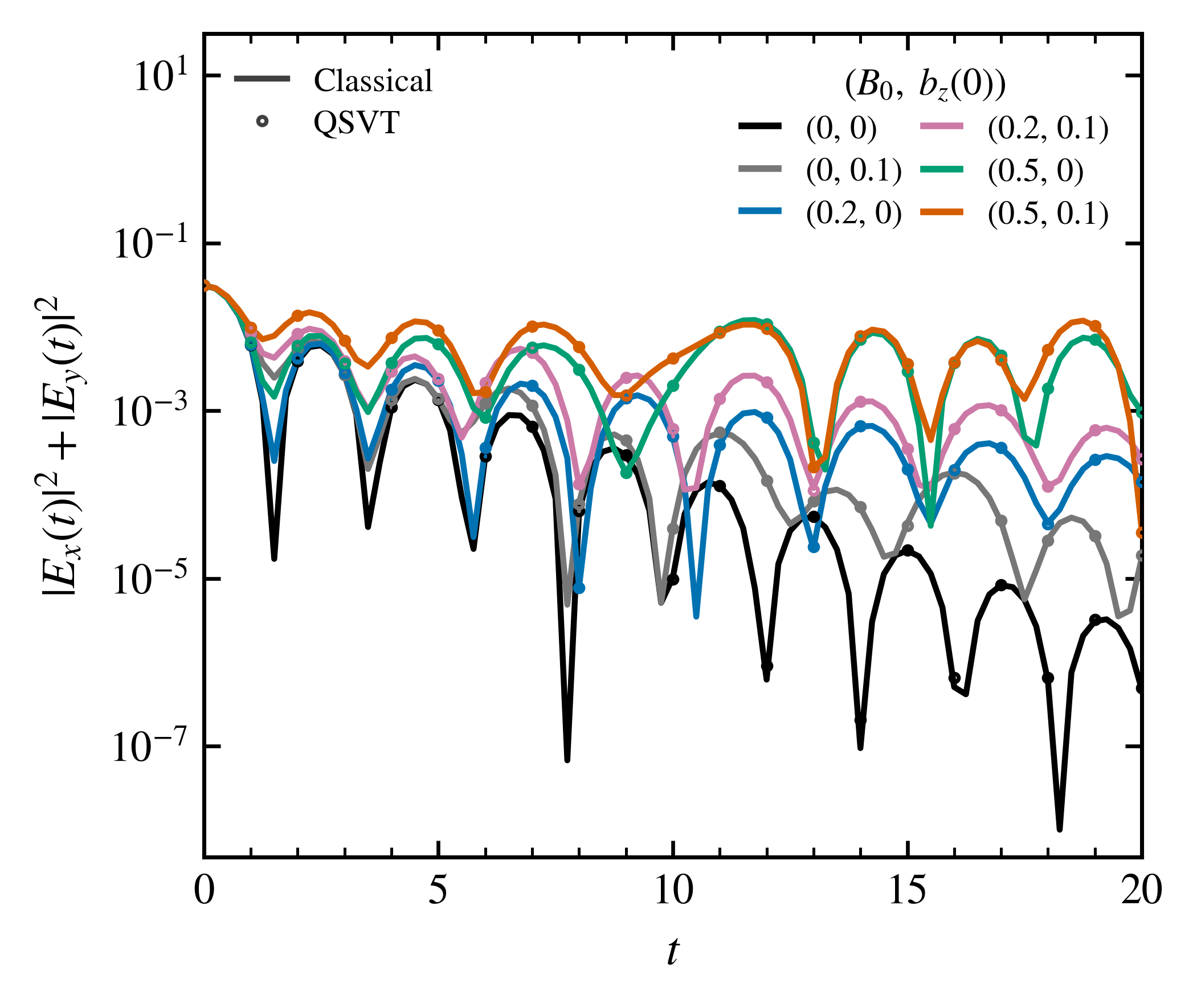}
    \caption{
    Evolution of the electric-field intensity, \(|E_x(t)|^2+|E_y(t)|^2\), for \(N_v=32\) velocity points per axis. The uniform background field \(\mathbf B_0=B_0\hat{\mathbf z}\) is varied over \(B_0=0,\,0.2,\,0.5\), with initial magnetic-perturbation amplitudes \(b_z(0)=0\) and \(0.1\). The background field enters the Hamiltonian, whereas \(b_z(0)\) specifies the initial amplitude of the dynamical magnetic perturbation.
    }
    \label{fig:magnetized_electric_evolution}
\end{figure}

\begin{figure}[]
    \centering
    \includegraphics[width=\columnwidth]
    {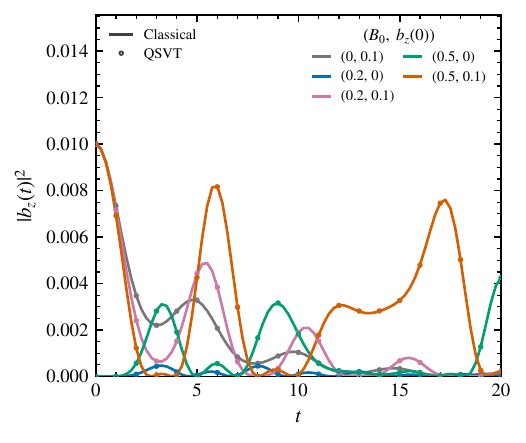}
    \caption{
    Evolution of the magnetic-perturbation intensity $|b_z(t)|^2$
    for $N_v=32$ velocity points per axis. The uniform background
    field $\mathbf{B}_0=B_0\hat{\mathbf{z}}$ is varied over
    $B_0=0,\,0.2,\,0.5$, with initial perturbation amplitudes
    $b_z(0)=0$ and $0.1$. The background field enters the
    Hamiltonian, while $b_z(0)$ specifies the initial amplitude
    of the dynamical magnetic perturbation. The case
    $B_0=b_z(0)=0$ is omitted because its magnetic intensity
    remains negligible.
    }
    \label{fig:magnetic_evolution}
\end{figure}

We consider $B_0=0,\,0.2,\,0.5$, each with initial perturbation
amplitudes $b_z(0)=0$ and $0.1$. The velocity grid contains $N_v=32$
points per axis,
$\Delta t=0.25$, $k_x=k_y=0.4$,
and $v_x,v_y\in[-4.5,4.5]$.
Figure~\ref{fig:magnetized_electric_evolution} shows that increasing the
background field modifies the electric-field oscillations and produces
more persistent field intensity over the simulated interval. A nonzero
initial magnetic perturbation further changes the oscillation amplitudes
and temporal structure through coupling between the electric and magnetic perturbations. The resulting trajectories exhibit oscillations and revivals
rather than a common exponential decay; consequently, we do not assign
a single damping rate to these curves.

The magnetic-field evolution in Fig.~\ref{fig:magnetic_evolution}
further illustrates the coupling between the kinetic and electromagnetic
degrees of freedom. For the chosen initial conditions, the magnetic
intensity remains negligible when $B_0=b_z(0)=0$. At nonzero $B_0$,
however, a magnetic perturbation develops even when $b_z(0)=0$. The
background field modifies the kinetic response, and the resulting
transverse electric field generates $b_z(t)$ through Faraday's law.
When $b_z(0)=0.1$, the initially present perturbation undergoes
oscillatory redistribution through the same coupled dynamics. This
behavior reflects evolution of the perturbation about a fixed
background field.

The accuracy of the simulated evolution is quantified
by the conditional-state error
\begin{equation}
\epsilon_{\mathrm{state}}(t)
=
\left\|
|\psi_{\mathrm{cond}}(t)\rangle
-e^{-iHt}|\psi_0\rangle
\right\|_2,
\label{eq:conditional_error}
\end{equation}
where $|\psi_{\mathrm{cond}}(t)\rangle$ denotes the
normalized system state obtained by projecting all
ancillary qubits onto their zero state. This metric
is evaluated directly from the simulated state vector
and is independent of finite-shot sampling errors.
The maximum conditional-state error observed in the
magnetized simulations is approximately
$3.64\times10^{-6}$. This agreement establishes
the accuracy of the quantum simulation for the selected discrete model.
 Classical calculations on finer velocity grids show that the trajectories remain sensitive to velocity resolution, particularly at \(B_0=0.5\). The changes become smaller upon successive refinement from \(N_v=32\) to \(64\) and \(128\). The present results therefore demonstrate faithful simulation
of the discretized magnetized dynamics, while quantitative conclusions
about continuum damping require further velocity-grid convergence.
\subsection{Error mitigation by zero-noise extrapolation}
\label{sec:zne}
Zero-Noise Extrapolation (ZNE) estimates the noiseless value of an observable by evaluating it
at several levels of increased noise exposure and extrapolating the results to zero noise limit
 \cite{Temme2017,LiBenjamin2017}.
We applied zero-noise extrapolation (ZNE) to the electric-field
intensity estimated by the QROM-style QSVT--OAA circuit. The
simulation was performed for $N_v=15$ velocity points, time step of
$\Delta t=0.25$ and a total time of $t=11$. 

\paragraph{Noise model and folding.}
In our study, the thermal relaxation of the control and target qubits was considered independently for each gate CX. For a single-qubit density matrix $\rho$ in the computational
basis, thermal relaxation over a gate duration $\tau$ gives
\begin{equation}
\mathcal{N}_{\tau}(\rho)=
\begin{pmatrix}
\rho_{00}+(1-r)\rho_{11} & c\rho_{01}\\
c\rho_{10} & r\rho_{11}
\end{pmatrix},
\end{equation}
where $r=e^{-\tau/T_1}$ is the fraction of excited-state population
retained, $c=e^{-\tau/T_2}$ is the coherence decay factor and $\tau$ is the time of a gate pulse.
After each ideal CX gate, we applied independent thermal relaxation
to its control and target qubits:
\begin{equation}
\rho' =
\left(\mathcal{N}_{\tau}^{(\mathrm{ctrl})}
      \circ \mathcal{N}_{\tau}^{(\mathrm{tgt})}\right)
\left(U_{\mathrm{CX}}\rho U_{\mathrm{CX}}^\dagger\right).
\end{equation}
Here $\mathcal{N}_{\tau}^{(j)}$ acts on qubit $j$ over the gate
duration $\tau$ and leaves the other qubits untouched.
The following parameters were chosen: $T_1$ = 40 ms, $T_2$ = 32 ms, a CX gate duration of $\tau$ = 300 ns and a zero equilibrium excited-state population. Single-qubit gates and readout were ideal, and qubits
were assumed to preserve their states during idle intervals.

We increased the
exposure by randomized local unitary folding
\cite{GiurgicaTiron2020}. Each CX was independently replaced by
three consecutive CX gates with probability $(\lambda-1)/2$.
Folding preserves the ideal circuit
action and increases the expected CX count by a factor $\lambda$, where $\lambda\in\{1,1.5,2,3\}$.

\begin{figure}[]
\centering
\includegraphics[width=\columnwidth]{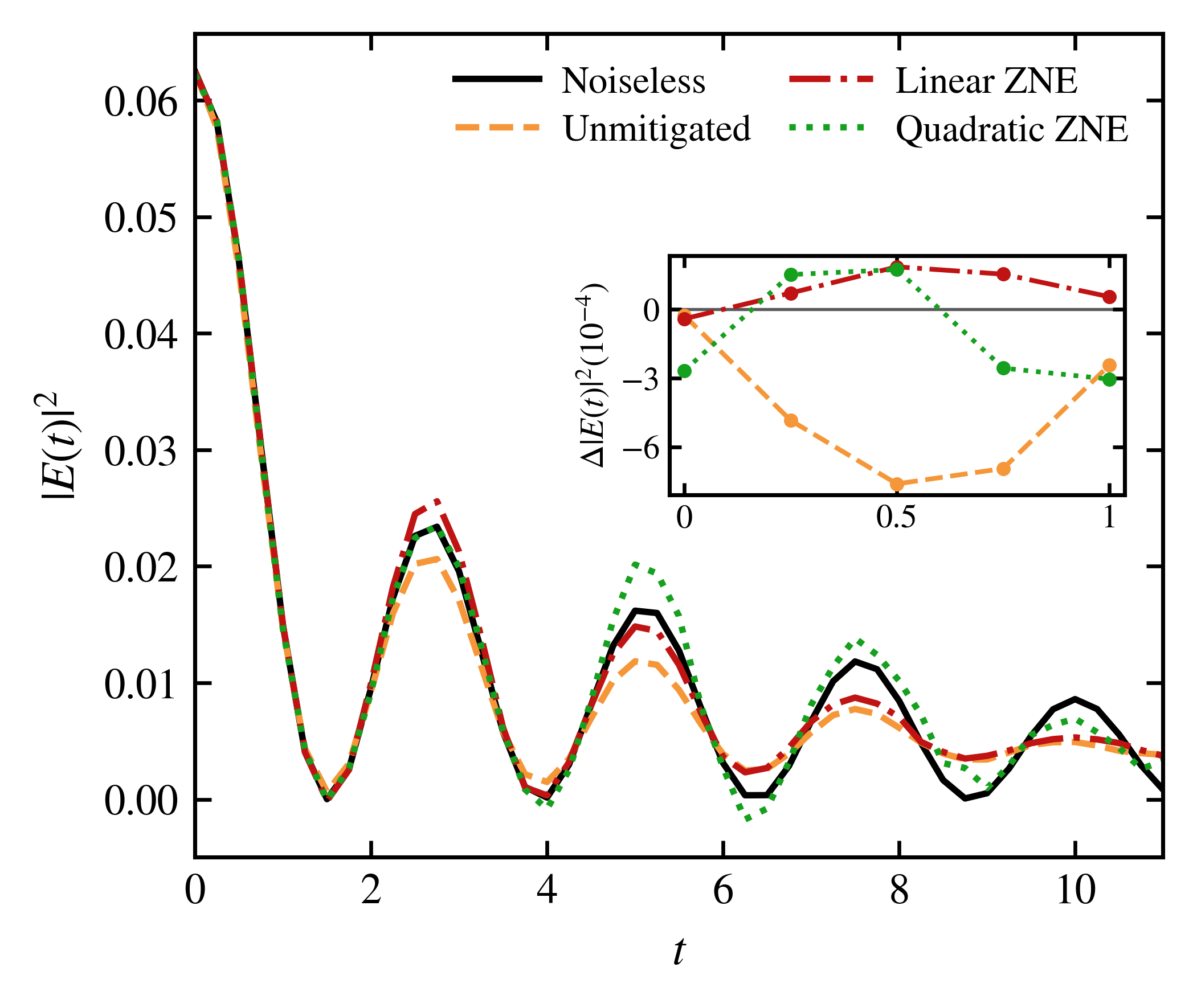}
\caption{Electric-field intensity $|E(t)|^2$ through $t=11$ for the
QROM-based QSVT--OAA circuit with CX-only thermal relaxation.
The noiseless circuit is compared with the unmitigated estimate
and the four-factor linear and quadratic ZNE estimates. The
finite-shot curves show one synthetic realization with
$4\times10^6$ initial preparations per estimator per observation
time. The inset shows the signed deviation
$\Delta |E(t)|^2= |E(t)_{noisy}|^2-|E(t)_{noiseless}|^2$ over
$0\leq t\leq1$, in units of $10^{-4}$. The extrapolated estimates are shown
without clipping.}
\label{fig:zne_evolution}
\end{figure}

\paragraph{Conditional measurement and extrapolation.}
At observation time $t$ and folding factor $\lambda$, the
conditional electric-field probability is
\begin{equation}
P_\lambda(t)
= \Pr_{\lambda,t}(F \mid a=0)
= \frac{\Pr_{\lambda,t}(F,a=0)}{\Pr_{\lambda,t}(a=0)},
\end{equation}
where $F$ denotes the electric-field basis outcome of the system
register and $a=0$ denotes the all-zero outcome of the QSVT ancilla
register.
At fixed $t$, we fitted the same four values of $P_\lambda(t)$ by
unweighted least squares using a linear model $b_0+b_1\lambda$ and
a quadratic model $c_0+c_1\lambda+c_2\lambda^2$. We evaluated each
fit at $\lambda=0$ and multiplied the intercept by the initial-state
normalization factor $\eta^2$ to estimate $|E(t)|^2$.

\paragraph{Mitigation results.}
We evaluated the fits using exact folding-averaged probabilities
and 200 synthetic finite-shot repetitions. The sampling model
represents a fresh random folding pattern for each preparation.
Each estimator received $4\times10^6$ initial preparations per
observation time. The ZNE fits used $10^6$ preparations at each
factor, while the unmitigated estimate used the full budget at
$\lambda=1$. We used the noiseless QROM circuit for the same discretized
problem as the reference. For each repetition, we computed the root mean square error (RMSE) in $|E(t)|^2$ over $0<t\leq11$, then averaged the RMSEs
across repetitions.

Both fits reduced the overall error, with quadratic ZNE lowering
the mean finite-shot RMSE by approximately $36\%$ relative to
the unmitigated estimate. 

\paragraph{Bias and sampling variability.}
At each observation time, the bias is the difference between the mean intensity over 200 simulated repetitions and the noiseless intensity. The sampling variance measures how much the individual estimates fluctuate around that mean. Over \(0<t\le11\), the RMS biases were \(2.22\times10^{-3}\) for the unmitigated estimate, \(1.67\times10^{-3}\) for linear ZNE, and \(1.34\times10^{-3}\) for quadratic ZNE. The corresponding RMS sampling standard deviations were \(3.98\times10^{-5}\), \(1.45\times10^{-4}\), and \(4.34\times10^{-4}\). The unmitigated estimate fluctuated the least but had the largest bias. Compared with linear ZNE, quadratic ZNE reduced the RMS bias by about \(20\%\) and roughly tripled the sampling standard deviation. At the tested shot budget, the reduction in bias outweighed the additional sampling fluctuations, giving quadratic ZNE the lower overall RMSE.

In Fig.~~\ref{fig:zne_evolution}, the curves are close to each other on the main scale for
early times when the circuit has been subjected to fewer noisy CX
gates. The inset shows the signed differences between them and the
noiseless curve. For later times, the unmitigated curve undershoots
several peaks, while the ZNE curves may be found above or below the
reference one. In a post hoc comparison, the linear ZNE showed the
smaller mean finite-shot RMSE for $0 < t \leq 6$, while the quadratic
ZNE gave a smaller RMSE for $6 < t \leq 11$. Hence, the full-interval
advantage of quadratic ZNE is dependent on the observation window.
As a control, we extrapolated $\Pr_{\lambda,t}(F,a=0)$ and
$\Pr_{\lambda,t}(a=0)$ separately and then divided their
zero-noise estimates. Compared with directly extrapolating
the conditional probability $\Pr_{\lambda,t}(F\mid a=0)$,
this increased the quadratic ZNE RMSE from $1.41\times10^{-3}$
to $1.76\times10^{-3}$ with finite shots (about $25\%$)
and from $1.33\times10^{-3}$ to $1.76\times10^{-3}$ with exact
probabilities (about $32\%$). 
The comparison characterizes mitigation of the conditional
electric-field intensity at the relaxation setting and preparation
budget studied here.

\section{Conclusion}
\label{sec5}

We investigated the circuit-level resource requirements of digital quantum simulation of linearized  Vlasov system using QSVT. Four block-encoding methods were compared: QROM-style  construction, FOQCS-LCU, FABLE, and unitary dilation, with the latter two serving as reference constructions. The methods were evaluated in terms of normalization factors, qubit requirements, and compiled circuit depths under consistent physical parameters. For the unmagnetized case, QROM-style block encoding achieved the lowest two-qubit depth among the methods considered. Despite having a larger normalization factor than unitary dilation, it reduced the two-qubit depth per QSVT–OAA evolution step by approximately a factor of eight. For the magnetized Vlasov system, we developed a structure-aware QROM-assisted LCU construction that reduced the block-encoding two-qubit depth by more than two orders of magnitude relative to unitary dilation. Although FOQCS-LCU also achieved comparatively low block-encoding depths, its larger normalization factor and ancilla requirements introduced additional resource overhead.

The simulated electric-field dynamics agreed with classical matrix-exponential solutions, reproducing electrostatic Landau damping and the evolution under different background magnetic fields. For the unmagnetized system, we further investigated linear and quadratic zero-noise extrapolation (ZNE) under a simulated thermal-relaxation noise model. Both methods reduced the mean root-mean-square error (RMSE) relative to unmitigated estimates at the tested shot budget, with quadratic extrapolation yielding the lowest mean error but greater statistical fluctuations. Alternative error-mitigation techniques may further improve the accuracy and reliability of QSVT-based simulations and is left for future work.

These results demonstrate that neither a smaller block-encoding normalization factor nor a lower circuit depth alone guarantees a more efficient QSVT simulation. Efficient QSVT-based Hamiltonian simulation therefore requires a balance between normalization and compiled circuit complexity, particularly for structured Hamiltonians arising in physics and scientific computing.

Future work may explore alternative block-encoding methods to further reduce normalization and circuit resources, as the constructions considered here are not necessarily optimal. Small-scale demonstrations on quantum hardware, together with hardware-aware circuit optimization, would provide a more realistic assessment of performance under device-specific noise and connectivity constraints. Extending these approaches to more general kinetic plasma models also remains an important direction for further investigation.
\subsection*{ACKNOWLEDGMENTS}
We acknowledge funding support from the National
Quantum Mission, an initiative of the Department of
Science and Technology, Govt. of India. We also acknowledge the support provided by the Foundation for
QC Innovation (FQCI), DST-NQM T-Hub at IISc Bengaluru, in facilitating this project.

\appendix
\section{Structured-QROM circuits}
\label{app:qrom}

\subsection{Electrostatic Vlasov--Poisson system}
\label{app:qrom-electrostatic}

\begin{figure}[]
\centering
\includegraphics[width=\columnwidth]{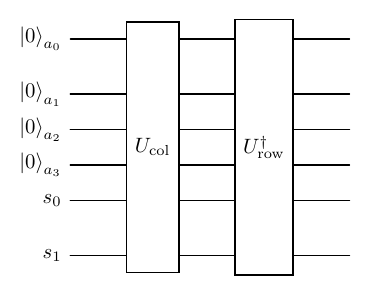}
\caption{Complete electrostatic QROM block-encoding circuit for
$N_v=3$. The four ancilla qubits are initialized in $|0\rangle$,
and $s_0$ and $s_1$ form the system register. The all-zero ancilla
block of $U_{\mathrm{row}}^\dagger U_{\mathrm{col}}$ encodes
$H_{\mathrm{ES}}/\alpha_{\mathrm{ES}}$.
Figure~\ref{fig:app-es-row-column} expands the two preparations.}
\label{fig:app-es-qrom-full}
\end{figure}

The electrostatic block encoding acts on four ancilla qubits and
an $n$-qubit system register of dimension $N=2^n=N_v+1$.
The final system address is assigned to the electric-field state
$|E\rangle=|N_v\rangle$. As shown in
Fig.~\ref{fig:app-es-qrom-full}, the circuit applies
$U_{\mathrm{col}}$ followed by $U_{\mathrm{row}}^\dagger$,
giving $U_{\mathrm{QROM}}^{(\mathrm{ES})}
=U_{\mathrm{row}}^\dagger U_{\mathrm{col}}$.

\paragraph{Row and column preparations}
The two preparations use the same four ancillas with
different assignments. The field flag $f$, lookup target
$t$, and constant-rotation target $a_c$ are
$(a_1,a_0,a_3)$ in $U_{\mathrm{row}}$ and $(a_3,a_2,a_1)$
in $U_{\mathrm{col}}$.
An $n$-controlled $X$ sets the flag on the all-ones field
address $|E\rangle$. The flag controls an $X$ followed by a
Hadamard on each system qubit, mapping the field address
to $|+\rangle^{\otimes n}$. On a velocity input, the address
is retained and a rotation $R_y(\theta_c)$ on $a_c$, with
$\theta_c=2\arccos c$, prepares
$c|0\rangle+\sqrt{1-c^2}|1\rangle$. This rotation is
controlled on $f=0$.

At system address $j$, the rotation multiplexer
$\mathcal M_y$ loads $|d_j|$ for $f=0$ and $|b_j|$ for
$f=1$ into the amplitude of $|0\rangle_t$. The phase of
the coefficient is then supplied by a controlled phase
of $+\pi/2$ in the row preparation and $-\pi/2$ in the
column preparation. Conjugating this gate by $X$ on
both wires restricts it to $t=0$ and a zero in the most
significant system bit. On the ordered symmetric grid,
this assigns the required phases to negative velocities.
The zero-velocity address has zero lookup amplitude on
$|0\rangle_t$, so it is unaffected by this phase operation.

\begin{figure}[t]
\centering
\includegraphics[width=\columnwidth]{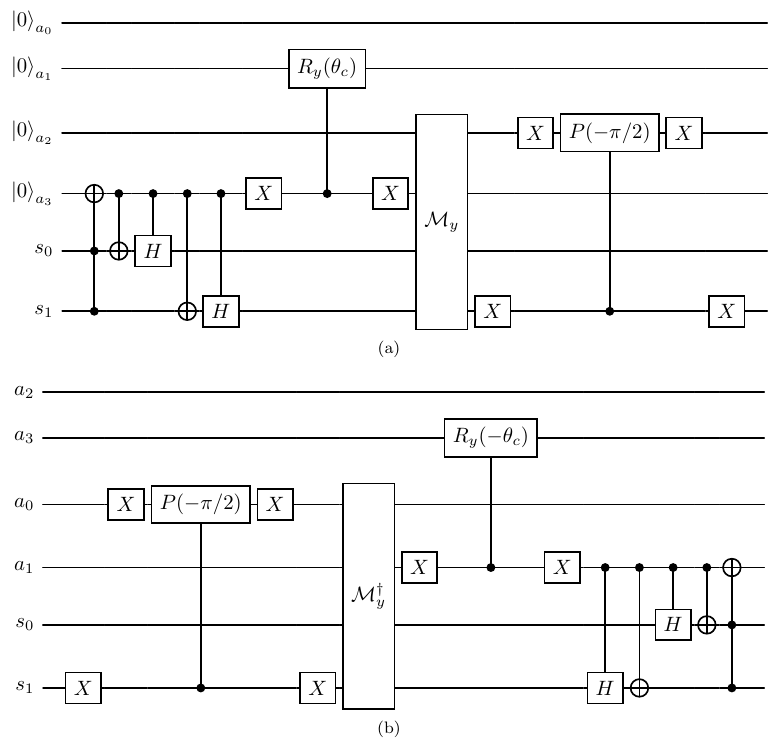}
\caption{Electrostatic preparation circuits for $N_v=3$.
(a) $U_{\mathrm{col}}$ and (b) $U_{\mathrm{row}}^\dagger$,
in the order applied in the block encoding. Wire labels
identify corresponding qubits across panels.
Figure~\ref{fig:app-es-gray-circuit} expands $\mathcal M_y$.}
\label{fig:app-es-row-column}
\end{figure}

Let $|R_j\rangle=U_{\mathrm{row}}|0^4,j\rangle$ and
$|C_j\rangle=U_{\mathrm{col}}|0^4,j\rangle$.
For two velocity inputs at address $j$, each
constant-rotation target overlaps with $|0\rangle$ in
the opposite preparation. Each overlap contributes $c$,
giving the diagonal prefactor $c^2$. For a field input
in the column preparation, the field flag sets $a_3=1$,
selecting the $\sqrt{1-c^2}$ amplitude of the row's
constant rotation. The field superposition contributes
$1/\sqrt{N}$ at address $j$. The two overlaps are therefore
\begin{align}
\langle R_j|C_j\rangle &= c^2(d_j^*)^2,
  \label{eq:app-es-diagonal}\\
\langle R_j|C_E\rangle &=
  \frac{\sqrt{1-c^2}}{\sqrt{N}}(d_jb_j)^*.
  \label{eq:app-es-coupling}
\end{align}
The reverse coupling is the complex conjugate.
Distinct velocity addresses are orthogonal, and the
field--field overlap vanishes because the two prepared
field states have opposite values on the flag wires.
Figure~\ref{fig:app-es-row-column} shows the circuits for
$N_v=3$, where the field flag is computed with a Toffoli gate.

\begin{figure*}[!tbp]
\centering
\includegraphics[width=0.93\textwidth]{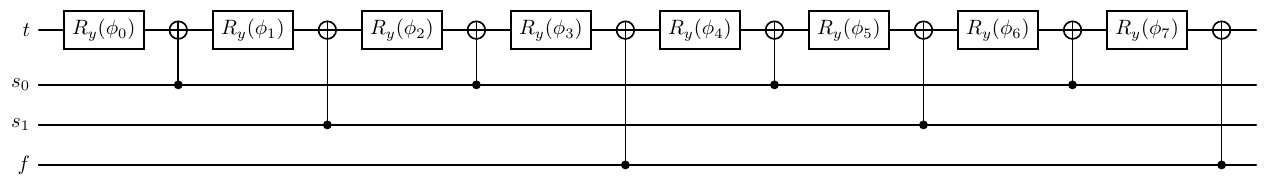}
\caption{Cyclic Gray-code lookup for $N_v=3$. Each
$R_y(\phi_r)$ rotation is followed by a CNOT on the
lookup target $t$.}
\label{fig:app-es-gray-circuit}
\end{figure*}  

\paragraph{Lookup synthesis}
The multiplexer applies $R_y(\theta_\lambda)$ to $t$,
with selector index $\lambda=j+Nf$. The desired angles
are $\theta_\lambda=2\arccos|d_j|$ for $f=0$ and
$\theta_\lambda=2\arccos|b_j|$ for $f=1$. The angles of
the elementary rotations in the cyclic Gray-code
decomposition are
\begin{equation}
\phi_r=\frac{1}{2N}\sum_{\lambda=0}^{2N-1}
(-1)^{\lambda\cdot\gamma(r)}\theta_\lambda,
\qquad \gamma(r)=r\oplus(r\gg1),
\label{eq:app-es-gray}
\end{equation}
for $0\le r<2N$, where $\oplus$ is bitwise XOR,
$r\gg1$ denotes a right shift by one bit, and the binary
inner product is taken modulo two. Each rotation is
followed by a CNOT controlled by the selector bit that
changes at the next Gray-code step, including the
return from the last code word to the first.

For the three-point grid $(-V,0,V)$, the selector angles
are $(\theta_0,\ldots,\theta_7)=(0,\pi,0,\pi,0,\pi,0,\pi)$.
Figure~\ref{fig:app-es-gray-circuit} shows the Gray-code
network with the system bits $s_0,s_1$ and field flag $f$
as selectors.

\subsection{Magnetized Vlasov--Maxwell System}
\label{app:qrom-magnetized}

We block encode each contribution to the magnetized Hamiltonian
separately and combine the resulting unitaries by a linear combination
of unitaries (LCU). The structured QROM circuits use classically
precomputed rotation angles and phases and require no quantum
random-access memory.

\subsubsection{Basis mapping and Hamiltonian decomposition}

We use a Cartesian velocity grid with $N_v=2^q$ points per axis,
where $q\geq1$ is the number of qubits needed to index one velocity
coordinate. The $N_v^2$ distribution amplitudes and three field
amplitudes give a physical dimension of $N_v^2+3$. We embed this
space in $D=2^n=2N_v^2$ computational basis states, using
$n=2q+1$ system qubits.

The basis addresses are
\begin{equation}
\begin{aligned}
|j_x,j_y\rangle &\equiv |j_xN_v+j_y\rangle,
\quad 0\leq j_x,j_y<N_v,\\
|E_x\rangle &= |N_v^2\rangle,\qquad
|E_y\rangle = |N_v^2+1\rangle,\\
|B_z\rangle &= |N_v^2+2\rangle,
\end{aligned}
\label{eq:app-mag-basis}
\end{equation}
where $j_x$ and $j_y$ index the two velocity coordinates.
The field states represent the electric perturbation components
$E_x$ and $E_y$ and the magnetic perturbation component $b_z(t)$ at address $|B_z\rangle$.
The Hamiltonian is zero on the unused basis states.

In this basis, the embedded magnetized Vlasov--Maxwell Hamiltonian is
\begin{equation}
H_{\mathrm{mag}}
= S + G_x + G_y + \sum_{\nu\in\{x,y\}}\sum_{r=0}^{1} M_{\nu,r} + W .
\label{eq:app-mag-partition}
\end{equation}
Here $S$ is the streaming operator, $G_p$ couples the distribution to
$E_p$ for $p\in\{x,y\}$, and $M_{\nu,r}$ is the magnetic matching
along velocity axis $\nu$, with $r=0$ and $r=1$ denoting even and odd
edges, respectively. The Maxwell term $W$ couples the electric and
magnetic perturbations.

For each nonzero term $C_\ell$ in Eq.~\eqref{eq:app-mag-partition},
the component unitary $U_\ell$ satisfies
\begin{equation}
(\langle0|_a\otimes I)U_\ell(|0\rangle_a\otimes I)
=\frac{C_\ell}{\alpha_\ell},
\label{eq:app-mag-local-block}
\end{equation}
where $\ell$ indexes the component, $a$ is its ancilla qubit,
$I$ is the identity on the system, and $\alpha_\ell>0$ is the
component normalization.

The circuit illustrations use $N_v=2$, so the system register
contains three qubits. In little-endian order, the bits
$s_0,s_1,s_2$ encode the address $j=s_0+2s_1+4s_2$.
Addresses $0$--$3$ represent velocity states, addresses $4$--$6$
represent $E_x$, $E_y$, and $B_z$, respectively, and address $7$
is unused.

At this resolution only the even magnetic matchings are nonzero,
denoted $M_x=M_{x,0}$ and $M_y=M_{y,0}$. The examples use
$k_x=k_y=0.4$, a uniform background field $B_0=0.2$ along $z$,
velocity endpoints $\pm V$ with $V=4.5$, and normalized light speed $c_n=1$.

\subsubsection{Streaming component}

The streaming operator is $S=\sum_{j=0}^{D-1}\xi_j|j\rangle\langle j|$,
where $\xi_j=k_xv_{x,j}+k_yv_{y,j}$ at velocity address $j$ and $\xi_j=0$
at field and padding addresses. Here $(k_x,k_y)$ is the spatial Fourier
wave vector and $(v_{x,j},v_{y,j})$ is the velocity at $j$.
For nonzero $S$, set $\alpha_S=\max_j|\xi_j|$ and
$a_j^{(S)}=\xi_j/\alpha_S$. The circuit is
\begin{equation}
 U_S=D(S)\mathcal M_y(S),\qquad
 \theta_j^{(S)}=2\arccos|a_j^{(S)}|.
 \label{eq:app-mag-stream-loader}
\end{equation}
The magnitude lookup $\mathcal M_y(S)$ applies $R_y(\theta_j^{(S)})$
to the ancilla $a$ conditioned on system address $j$. For an input
$|0\rangle_a$, the amplitude of the ancilla-zero output is
$\cos(\theta_j^{(S)}/2)=|a_j^{(S)}|$. The diagonal gate $D(S)$
flips the sign of $|0\rangle_a|j\rangle$ when $\xi_j<0$ and acts
as the identity on all other basis states. Thus the ancilla-zero
block is $S/\alpha_S$.

\begin{figure}[!tbp]
\centering
\includegraphics[width=0.57\columnwidth]{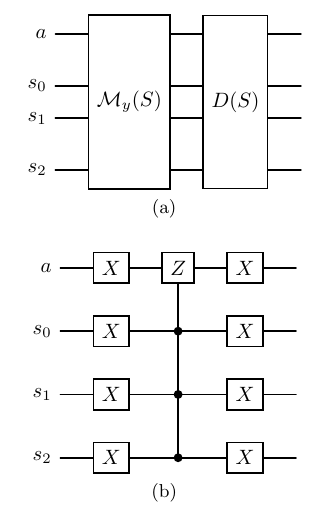}
\caption{Streaming block for $N_v=2$: (a) coefficient-magnitude
lookup followed by $D(S)$; (b) explicit multiqubit phase gate
for $D(S)$, which changes the sign of the accepted $|000\rangle$
velocity state.}
\label{fig:app-mag-stream}
\end{figure}

For the illustrated $N_v=2$ instance, $\alpha_S=3.6$. In ascending
address order, the normalized coefficients and rotation angles are
\begin{equation}
\begin{aligned}
 \boldsymbol a^{(S)}&=(-1,0,0,1,0,0,0,0),\\
 \boldsymbol\theta^{(S)}&=(0,\pi,\pi,0,\pi,\pi,\pi,\pi).
\end{aligned}
 \label{eq:app-mag-stream-nv2}
\end{equation}
Only the joint state $|0,000\rangle=|0\rangle_a|000\rangle$ acquires
a minus sign, so
\begin{equation}
 D(S)=I-2|0,000\rangle\langle0,000|.
 \label{eq:app-mag-stream-D}
\end{equation}
The circuit applies $X$ on all four wires before and after a
three-controlled $Z$ targeting the ancilla [Fig.~\ref{fig:app-mag-stream}].

\subsubsection{Electric-field coupling components}

\begin{figure*}[tbp]
\centering

\begin{minipage}[c]{0.48\textwidth}
    \centering
    \includegraphics[width=\linewidth]
    {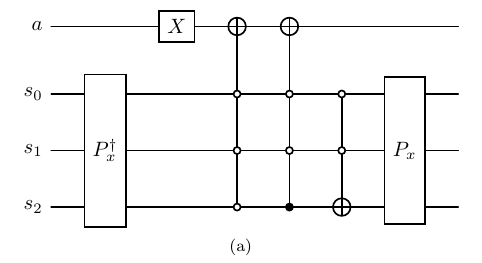}
\end{minipage}\hfill
\begin{minipage}[c]{0.48\textwidth}
    \centering
    \includegraphics[width=\linewidth]
    {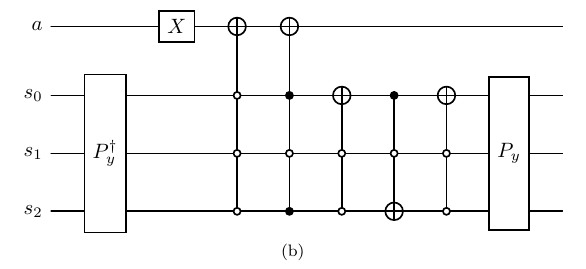}
\end{minipage}

\par\vspace{8pt}

\begin{minipage}[c]{0.48\textwidth}
    \centering
    \includegraphics[width=\linewidth]
    {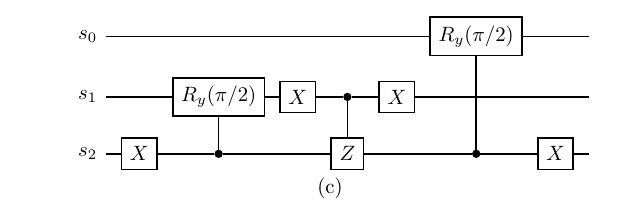}
\end{minipage}\hfill
\begin{minipage}[c]{0.48\textwidth}
    \centering
    \includegraphics[width=\linewidth]
    {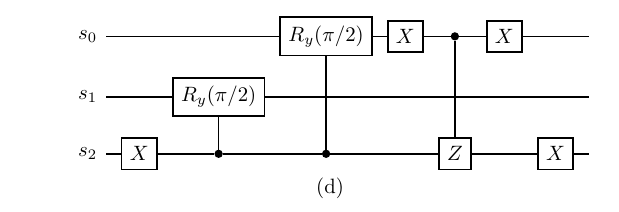}
\end{minipage}

\caption{
Electric-field coupling circuits at $N_v=2$:
(a) $U_{G_x}$, (b) $U_{G_y}$,
(c) the $P_x$ profile loader, and
(d) the $P_y$ profile loader.
Open and filled controls indicate zero and one, respectively.
}
\label{fig:app-mag-electric}
\end{figure*}

Each electric-field state $|E_p\rangle$, $p\in\{x,y\}$, couples
to a single velocity profile $|g_p\rangle$,
\begin{equation}
\begin{aligned}
 G_p&=|g_p\rangle\langle E_p|+|E_p\rangle\langle g_p|,\\
 |g_p\rangle&=\sum_{j=0}^{N_v^2-1}\mu_jv_{p,j}|j\rangle,\\
 \mu_j&=\sqrt{\Delta v_x\Delta v_y f_M(v_{x,j},v_{y,j})}.
\end{aligned}
\label{eq:app-mag-coupling-profile}
\end{equation}
Here $v_{p,j}$ is the velocity component along $p$ at address $j$,
$\Delta v_x,\Delta v_y$ are the grid spacings, and $f_M$ is the
equilibrium Maxwellian $f_M=(2\pi)^{-1}\exp[-(v_x^2+v_y^2)/2]$. Set $\alpha_{G_p}=\|g_p\|_2$ and
$|\widehat g_p\rangle=|g_p\rangle/\alpha_{G_p}$.

The Maxwellian factorizes, so the profile loader $P_p$ prepares
$P_p|0^n\rangle=|\widehat g_p\rangle$ using independent rotations
on the two velocity registers. Within the velocity sector,
\begin{equation}
 |\widehat g_x\rangle=|u_x\rangle|h_y\rangle,\qquad
 |\widehat g_y\rangle=|h_x\rangle|u_y\rangle,
\end{equation}
where $|h_\nu\rangle$ and $|u_\nu\rangle$ are the normalized
samples of $e^{-v_\nu^2/4}$ and $v_\nu e^{-v_\nu^2/4}$,
respectively. Uniformly controlled $R_y$ rotations load the
magnitudes and diagonal phases supply the signs. The loader acts
as the identity on field and padding addresses.

The reference circuit $U_{K_p}$ flips ancilla $a$ for every address
except $0$ and $E_p$, then exchanges those two addresses. Its
ancilla-zero block is
\begin{equation}
 K_p=|0^n\rangle\langle E_p|+|E_p\rangle\langle0^n|.
\end{equation}
Conjugating by $P_p$ replaces $|0^n\rangle$ with the normalized
profile [Fig.~\ref{fig:app-mag-electric}(a,b)],
\begin{equation}
 U_{G_p}=(I_a\otimes P_p)U_{K_p}(I_a\otimes P_p^\dagger),
 \label{eq:app-mag-electric-unitary}
\end{equation}
\begin{equation}
 \langle0|_aU_{G_p}|0\rangle_a
 =P_pK_pP_p^\dagger=G_p/\alpha_{G_p},
 \label{eq:app-mag-electric-block}
\end{equation}
where $I_a$ is the ancilla identity.

For $N_v=2$, the even and odd profiles reduce to
$(|0\rangle+|1\rangle)/\sqrt{2}$ and
$(-|0\rangle+|1\rangle)/\sqrt{2}$, respectively.
In Fig.~\ref{fig:app-mag-electric}(c,d), $\mathcal R_b$ applies
$R_y(\pi/2)$ to $s_b$ when $s_2=0$, and $D_{00}(s_b,s_2)$
changes the sign only when both bits are zero. With the rightmost
gate acting first, the loaders are
\begin{equation}
\begin{aligned}
 P_x&=\mathcal R_0 D_{00}(s_1,s_2)\mathcal R_1,\\
 P_y&=D_{00}(s_0,s_2)\mathcal R_0\mathcal R_1.
\end{aligned}
\label{eq:app-mag-electric-profiles}
\end{equation}

\subsubsection{Magnetic matching components}

\begin{figure*}[!tbp]
\centering
\begin{minipage}[c]{0.48\textwidth}\centering
\includegraphics[width=\linewidth,height=0.20\textheight,keepaspectratio]{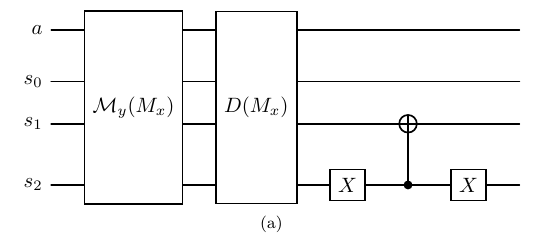}
\end{minipage}\hfill
\begin{minipage}[c]{0.48\textwidth}\centering
\includegraphics[width=\linewidth,height=0.20\textheight,keepaspectratio]{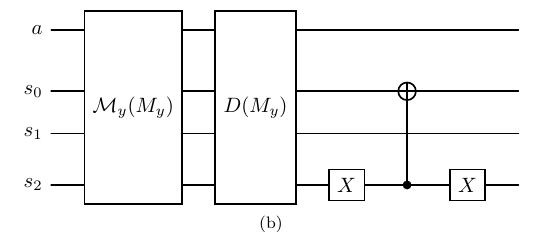}
\end{minipage}
\par\vspace{8pt}
\begin{minipage}[c]{0.48\textwidth}\centering
\includegraphics[width=\linewidth,height=0.20\textheight,keepaspectratio]{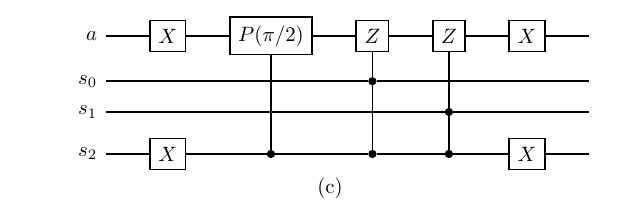}
\end{minipage}\hfill
\begin{minipage}[c]{0.48\textwidth}\centering
\includegraphics[width=\linewidth,height=0.20\textheight,keepaspectratio]{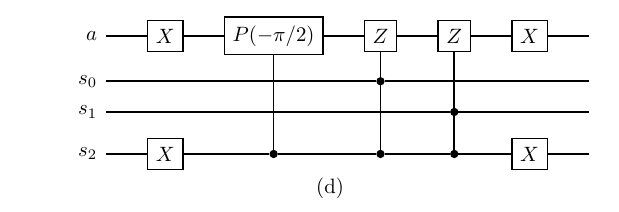}
\end{minipage}
\caption{Magnetic matching blocks at $N_v=2$: (a) $U_{M_x}$,
(b) $U_{M_y}$, (c) $D(M_x)$, and (d) $D(M_y)$.
The phase gates $P(\pm\pi/2)$ on ancilla $a$ are controlled by $s_2$.}
\label{fig:app-mag-magnetic}
\end{figure*}

The background field contributes
\begin{equation}
 M=\frac{iB_0}{c_n}(V_yD_x-V_xD_y)
   =\sum_{\nu\in\{x,y\}}\sum_{r=0}^{1}M_{\nu,r},
 \label{eq:app-mag-derivative}
\end{equation}
where $V_\nu=\operatorname{diag}(v_{\nu,j})$ and $D_\nu$ is the
centered difference along $\nu$ with upper and lower neighbor coefficients $\pm(2\Delta v_\nu)^{-1}$, respectively.
Transitions outside the grid are omitted. The matching $M_{\nu,r}$
contains the disjoint nearest-neighbor pairs along $\nu$ whose lower
coordinate index has parity $r$.

For a nonzero matching, $P_{\nu,r}$ exchanges the paired addresses.
We use $P_{\nu,r}$ for both the permutation and its unitary action
$|j\rangle\mapsto|P_{\nu,r}(j)\rangle$. The coefficient loaded at
source address $j$ is
\begin{equation}
\begin{aligned}
 a_j^{(\nu,r)}
 &=\frac{\langle P_{\nu,r}(j)|M_{\nu,r}|j\rangle}
          {\alpha_{\nu,r}},\\
 \alpha_{\nu,r}&=\max_{i,j}|\langle i|M_{\nu,r}|j\rangle|.
\end{aligned}
 \label{eq:app-mag-matching-table}
\end{equation}
Unpaired addresses have zero accepted amplitude, including at the
boundaries where the circuit may exchange the two unpaired endpoints.
The magnitude lookup rotates ancilla $a$ by
$\theta_j^{(\nu,r)}=2\arccos|a_j^{(\nu,r)}|$, and the diagonal gate
$D(a^{(\nu,r)})$ supplies the complex phase on the ancilla-zero
branch for each nonzero coefficient. The permutation then moves the
output to its partner address:
\begin{equation}
 U_{\nu,r}=(I_a\otimes P_{\nu,r})D(a^{(\nu,r)})
            \mathcal M_y(\theta^{(\nu,r)}).
 \label{eq:app-mag-matching-unitary}
\end{equation}
The ancilla-zero block maps $|j\rangle$ to
$a_j^{(\nu,r)}|P_{\nu,r}(j)\rangle$, giving
$M_{\nu,r}/\alpha_{\nu,r}$.

For $N_v=2$, the permutations for $M_x$ and $M_y$ flip $s_1$ and
$s_0$, respectively, conditioned on the velocity sector $s_2=0$.
The normalizations are $\alpha_{M_x}=\alpha_{M_y}=0.05$. In
ascending address order, the lookup coefficients are
\begin{equation}
 \begin{aligned}
 \boldsymbol a^{(M_x)}&=i(1,-1,-1,1,0,0,0,0),\\
 \boldsymbol a^{(M_y)}&=-\boldsymbol a^{(M_x)}.
\end{aligned}
 \label{eq:app-mag-matching-nv2}
\end{equation}
Thus both lookups use angle $0$ on the velocity addresses and $\pi$
elsewhere. In Fig.~\ref{fig:app-mag-magnetic}(c,d), the phase network
between the surrounding $X$ gates is
\begin{equation}
 Q_\omega=\mathrm{CP}_{s_2,a}(\omega)
           \mathrm{CCZ}_{s_0,s_2,a}\mathrm{CCZ}_{s_1,s_2,a},
 \label{eq:app-mag-matching-Q}
\end{equation}
where $\mathrm{CP}_{s_2,a}(\omega)$ applies $P(\omega)$ to $a$
controlled by $s_2$, and $\mathrm{CCZ}_{u,v,a}$ applies $Z$ to $a$
controlled by $u,v$. The complete phase gate is
\begin{equation}
 D(M_\nu)=X_aX_{s_2}Q_{\sigma_\nu\pi/2}X_{s_2}X_a,
 \qquad (\sigma_x,\sigma_y)=(+1,-1).
 \label{eq:app-mag-matching-phases}
\end{equation}
The surrounding $X$ gates restrict the phase to inputs with
$a=s_2=0$, where it is $\sigma_\nu i(-1)^{s_0+s_1}$.

\raggedbottom
\subsubsection{Maxwell field coupling}

\begin{figure}[!htbp]
\centering
\includegraphics[width=0.94\columnwidth]{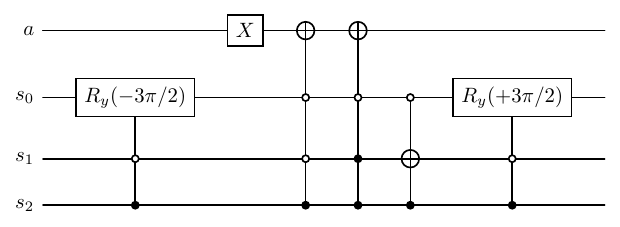}
\caption{Maxwell block encoding $U_W$ for $N_v=2$, with the field
basis rotations, address predicates, and the $|E_x\rangle$
--$|B_z\rangle$ transposition.}
\label{fig:app-mag-maxwell}
\end{figure}

The Maxwell term $W$ couples the magnetic perturbation $|B_z\rangle$
to the electric field transverse to the Fourier wave vector
$(k_x,k_y)$. For $K=\sqrt{k_x^2+k_y^2}>0$, the normalized
transverse field state is
\begin{equation}
 |E_\perp\rangle=\frac{-k_y|E_x\rangle+k_x|E_y\rangle}{K}.
 \label{eq:app-mag-Eperp}
\end{equation}
With $\alpha_W=c_nK$, where $c_n$ is the normalized speed of light,
\begin{equation}
 W=\alpha_W\bigl(|E_\perp\rangle\langle B_z|
                 +|B_z\rangle\langle E_\perp|\bigr).
 \label{eq:app-mag-maxwell-H}
\end{equation}
For $K=0$, $W$ vanishes and is omitted from the selector.

The field rotation $R_W$ maps $|E_x\rangle$ to $|E_\perp\rangle$
and leaves $|B_z\rangle$ fixed. It applies $R_y(2\phi)$ to $s_0$,
with $\phi=\operatorname{atan2}(k_x,-k_y)$, conditioned on the
higher bits shared by $|E_x\rangle$ and $|E_y\rangle$.
For the $N_v=2$ example, the control condition is
$(s_2,s_1)=(1,0)$ and $\phi=3\pi/4$.

Let $U_{K_W}$ flip ancilla $a$ unless the system address is
$E_x$ or $B_z$, then swap those two system addresses. Its
ancilla-zero block is
\begin{equation}
 K_W=|E_x\rangle\langle B_z|+|B_z\rangle\langle E_x|.
 \label{eq:app-mag-W-block}
\end{equation}
Applying $R_W^\dagger$ before this reference circuit and $R_W$ after
it gives the block encoding
\begin{equation}
\begin{aligned}
 U_W&=(I_a\otimes R_W)U_{K_W}(I_a\otimes R_W^\dagger),\\
 \langle0|_a U_W|0\rangle_a&=R_WK_WR_W^\dagger=W/\alpha_W,
\end{aligned}
 \label{eq:app-mag-W-unitary}
\end{equation}
where $I_a$ is the identity on the ancilla. Figure~\ref{fig:app-mag-maxwell}
shows this sequence for $N_v=2$.

\begingroup
\setlength{\parskip}{0pt}
\setlength{\abovedisplayskip}{6pt}
\setlength{\belowdisplayskip}{6pt}
\setlength{\abovedisplayshortskip}{3pt}
\setlength{\belowdisplayshortskip}{4pt}
\subsubsection{Coherent component selection and complete block encoding}

\begin{figure*}[!tbp]
\centering
\includegraphics[width=0.91\textwidth]{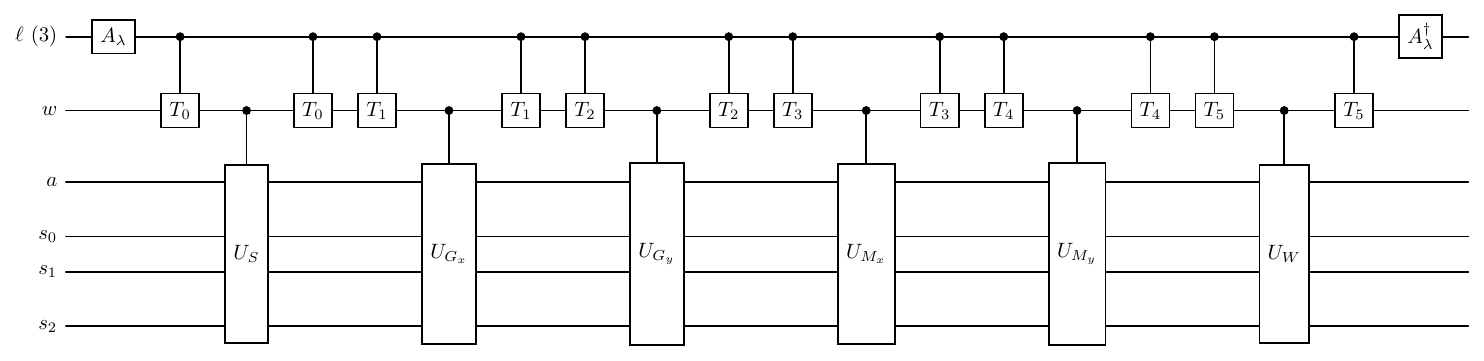}
\caption{Complete eight-qubit magnetized structured-QROM circuit.
The component-label state is prepared by $A_\lambda$, each $T_\ell$
computes and uncomputes its equality predicate on workspace $w$,
and the corresponding $U_\ell$ is conditionally selected.
The label is a three-qubit register, shown as a bundled wire.}
\label{fig:app-mag-full}
\end{figure*}

Let $L$ be the number of nonzero components $C_\ell$ in
Eq.~\eqref{eq:app-mag-partition}. Define
$\alpha_{\mathrm{QROM}}=\sum_{\ell=0}^{L-1}\alpha_\ell$ and
$p_\ell=\alpha_\ell/\alpha_{\mathrm{QROM}}$.
On the $m=\lceil\log_2 L\rceil$ qubits of the label register
$\lambda$, uniformly controlled $R_y$ rotations prepare
\begin{equation}
 A_\lambda|0^m\rangle
 =\sum_{\ell=0}^{L-1}\sqrt{p_\ell}\,|\ell\rangle.
 \label{eq:app-mag-prep}
\end{equation}

For each $\ell$, the address check $T_\ell$ flips the workspace
qubit $w$ if the label equals $\ell$. Controlled on $w=1$, $U_\ell$
acts on the shared ancilla $a$ and system register $s$. Reapplying
$T_\ell$ restores $w$ to zero. For any state $|\phi\rangle_{as}$,
the resulting operation satisfies
\begin{equation}
 \mathrm{SELECT}\,|\ell,0\rangle_{\lambda w}|\phi\rangle_{as}
 =|\ell,0\rangle_{\lambda w}U_\ell|\phi\rangle_{as},
 \label{eq:app-mag-select}
\end{equation}
with $U_\ell=I$ for unused labels. The full circuit is
\begin{equation}
 U_{\mathrm{QROM}}=
 (A_\lambda^\dagger\otimes I)\,\mathrm{SELECT}\,(A_\lambda\otimes I),
 \label{eq:app-mag-full-unitary}
\end{equation}
where $I$ acts on $w,a,s$. Since
$\langle0^m|A_\lambda^\dagger|\ell\rangle=\sqrt{p_\ell}$,
each component contributes with weight $p_\ell$ to the zero-label
output. Projecting all $m+2$ auxiliary qubits onto zero and using
Eq.~\eqref{eq:app-mag-local-block} gives
\begin{equation}
\begin{aligned}
 &(\langle0^{m+2}|\otimes I_s)U_{\mathrm{QROM}}
 (|0^{m+2}\rangle\otimes I_s)\\
 &\quad=\sum_{\ell=0}^{L-1}p_\ell\frac{C_\ell}{\alpha_\ell}
 =\frac{H_{\mathrm{mag}}}{\alpha_{\mathrm{QROM}}},
\end{aligned}
 \label{eq:app-mag-complete-block}
\end{equation}
where $I_s$ is the system identity.

For $N_v=2$ [Fig.~\ref{fig:app-mag-full}], labels $000$ through
$101$ select $(S,G_x,G_y,M_x,M_y,W)$ in order. Labels $110$ and
$111$ have zero amplitude. The three system qubits, three label
qubits, $a$, and $w$ give eight qubits in total. The component
normalizations are
\begin{equation}
\begin{aligned}
 \alpha_S&=3.6,&\alpha_{G_x}=\alpha_{G_y}&\simeq0.001294683,\\
 \alpha_{M_x}=\alpha_{M_y}&=0.05,&\alpha_W&\simeq0.565685425,
\end{aligned}
\label{eq:app-mag-component-alphas}
\end{equation}
\begin{equation}
\alpha_{\mathrm{QROM}}\simeq4.268274791.
\label{eq:app-mag-full-alpha}
\end{equation}

We verified the six component blocks individually and simulated the
complete eight-qubit logical circuit. The maximum absolute entrywise
error of its projected block relative to
$H_{\mathrm{mag}}/\alpha_{\mathrm{QROM}}$ was $3.33\times10^{-16}$.
\par\endgroup

\section{Circuit implementation of FOQCS--LCU block encoding}
\label{app:foqcs}
\subsection{Electrostatic Vlasov--Poisson system}
\label{app:foqcs-es}

We detail the gate-level realization of the lower-depth
interference variant of FOQCS--LCU used for the electrostatic
Hamiltonian. The construction represents Pauli operators by
binary $X$- and $Z$-check masks and uses distinct left and right
ancillary preparations. Its SELECT operator requires only CNOT
and controlled-$Z$ gates; the nontrivial coefficient signs and
orientation phases are incorporated into the preparations.
No quantum random-access memory or Dicke-state preparation is assumed.

\subsubsection{Check-mask representation and normalization}

For $N=N_v+1=2^n$, the velocity states are labeled
$\ket{x}$ ($0\leq x<N-1$) and the electric field is
$\ket{F}=\ket{N-1}$. The discretized Hamiltonian is
\begin{equation}
\begin{split}
H_{\rm es}={}&\sum_{x=0}^{N-2}h_x\ket{x}\bra{x}\\
&+\sum_{x=0}^{N-2}g_x
 \bigl(\ket{x}\bra{F}+\ket{F}\bra{x}\bigr),
\end{split}
\label{eq:foqcs-es-H}
\end{equation}
where $h_x=kv_x$ and
$g_x=v_x\sqrt{\Delta v\,f_M(v_x)}$.
Set $h_F=0$. With binary check masks
$\mathbf i,\mathbf j\in\{0,1\}^n$, define
\begin{equation}
\Sigma_{\mathbf i,\mathbf j}
=Z^{\mathbf j}X^{\mathbf i}
=\bigotimes_{q=0}^{n-1}Z_q^{j_q}X_q^{i_q}.
\label{eq:foqcs-es-check}
\end{equation}
The velocity diagonal is expanded by a Walsh transform,
\begin{equation}
\begin{gathered}
H_{\rm diag}=\sum_{\mathbf j}\beta_{\mathbf j}Z^{\mathbf j},\\[-1pt]
\beta_{\mathbf j}=\frac{1}{N}\sum_{x=0}^{N-1}
 h_x(-1)^{\mathbf j\cdot\mathbf x},
\end{gathered}
\label{eq:foqcs-es-walsh}
\end{equation}
where binary dot products are evaluated modulo two.
We write
\begin{equation}
D_0=\sum_{\mathbf j}|\beta_{\mathbf j}|,
\qquad G_0=\sum_{x=0}^{N-2}|g_x|,
\label{eq:foqcs-es-weights}
\end{equation}
and use the interference-variant normalization
\begin{equation}
{\alpha_F=D_0+2G_0.}
\label{eq:foqcs-es-alpha}
\end{equation}
This normalization is specific to the two-orientation
preparation used here and is not identified with that of
the parity-based FOQCS variant.

\subsubsection{Ancillas and selection network}

\begin{figure}[tbp]
    \centering
    \includegraphics[
        width=0.92\columnwidth,
        keepaspectratio
    ]{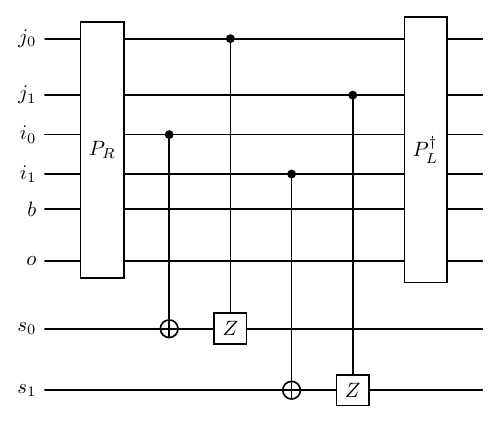}
    \caption{Complete FOQCS--LCU block encoding for $N_v=3$.
    The six ancillas encode the two check-mask registers, branch flag,
    and orientation qubit. The SELECT operation lies between
    $P_R$ and $P_L^{\dagger}$.}
    \label{fig:foqcs-es-full}
\end{figure}

The $2n+2$ ancillas comprise an $n$-qubit $Z$-mask
register $J$, an $n$-qubit $X$-mask register $I$, a branch
flag $b$, and an orientation qubit $o$. With $n$ system
qubits, the unitary acts on $3n+2$ qubits and has the form
\begin{equation}
U_F=P_L^{\dagger}\,\mathrm{SELECT}\,P_R,
\qquad
\begin{cases}
P_L\ket{0^{2n+2}}=\ket{L},\\
P_R\ket{0^{2n+2}}=\ket{R}.
\end{cases}
\label{eq:foqcs-es-unitary}
\end{equation}
For each system qubit $s_q$, SELECT applies
$CX(i_q,s_q)$ followed by $CZ(j_q,s_q)$, i.e.,
\begin{equation}
\mathrm{SELECT}
=\prod_{q=0}^{n-1}
\bigl[CZ_{j_q,s_q}\,CX_{i_q,s_q}\bigr].
\label{eq:foqcs-es-select}
\end{equation}
The flag and orientation qubits do not directly control
SELECT. The complete $n=2$ circuit is shown in
Fig.~\ref{fig:foqcs-es-full}.

\begin{figure*}[t]
    \centering
    \includegraphics[
        width=0.93\textwidth,
        keepaspectratio
    ]{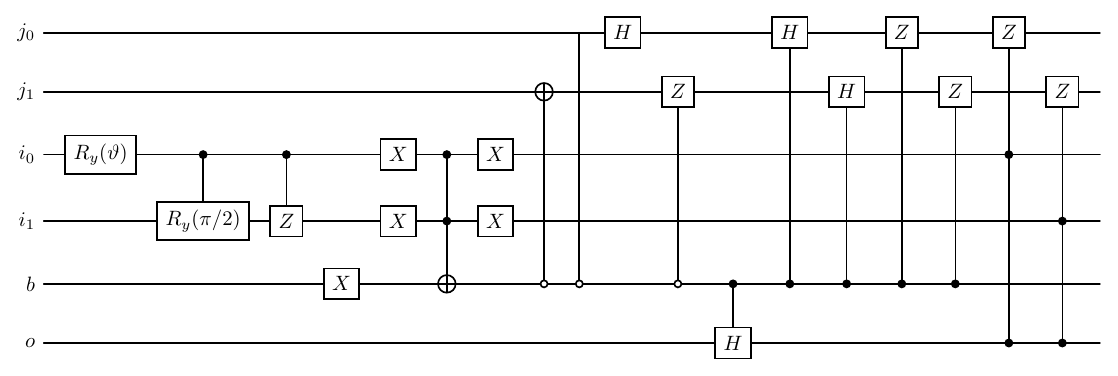}

    \vspace{5pt}

    \includegraphics[
        width=0.68\textwidth,
        keepaspectratio
    ]{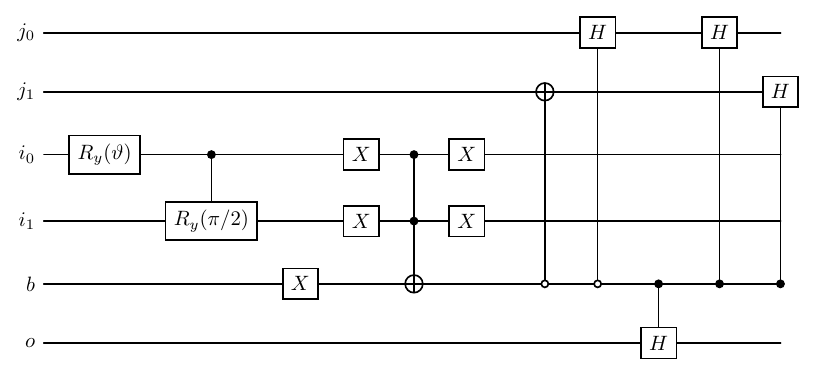}

    \caption{Explicit ancillary-state preparation circuits for $N_v=3$.}
    \label{fig:foqcs-es-preparation}
\end{figure*}
The upper circuit implements $P_R$, including the signed
coefficient amplitudes and conditional interference phases;
the lower circuit implements $P_L$, containing the corresponding
unsigned amplitudes. The full block encoding uses $P_L^\dagger$
after $P_R$ and $P_L^{\dagger}$.
\begin{figure*}
\label{fig:foqcs-es-preparations}
\end{figure*}

\subsubsection{Coefficient-state preparation}

On the diagonal branch ($\mathbf i=\mathbf0$), the
ancilla amplitudes are proportional to the square roots
of the Walsh weights. Define
\begin{equation}
A=\sqrt{\frac{D_0}{\alpha_F}},\qquad
r_{\mathbf i}=\sqrt{\frac{2|g_{F\oplus i}|}{\alpha_F}}
\quad(\mathbf i\ne0),
\label{eq:foqcs-es-amplitudes}
\end{equation}
so that $A^2+\sum_{\mathbf i\ne0}r_{\mathbf i}^2=1$.
The diagonal terms in the two preparations are
\begin{equation}
\begin{split}
\ket{L_d}&=A\sum_{\mathbf j}
\sqrt{\frac{|\beta_{\mathbf j}|}{D_0}}
\ket{\mathbf j,\mathbf0,0,0},\\
\ket{R_d}&=A\sum_{\mathbf j}
\operatorname{sgn}(\beta_{\mathbf j})
\sqrt{\frac{|\beta_{\mathbf j}|}{D_0}}
\ket{\mathbf j,\mathbf0,0,0}.
\end{split}
\label{eq:foqcs-es-diag-prep}
\end{equation}
Zero coefficients contribute no prepared amplitude.
For nonzero $X$ mask $\mathbf i$, the corresponding
velocity address is $x=F\oplus i$. The off-diagonal
preparations distribute each weight over a uniform $J$
register and two orientation states:
\begin{equation}
\begin{split}
\ket{L_s}={}&\sum_{\mathbf i\ne0}
\frac{r_{\mathbf i}}{\sqrt{2N}}
\sum_{\mathbf j,o}
\ket{\mathbf j,\mathbf i,1,o},\\
\ket{R_s}={}&\sum_{\mathbf i\ne0}
\frac{r_{\mathbf i}\,\operatorname{sgn}(g_{F\oplus i})}
{\sqrt{2N}}
\sum_{\mathbf j,o}\chi_{\mathbf i\mathbf j o}
\ket{\mathbf j,\mathbf i,1,o},
\end{split}
\label{eq:foqcs-es-star-prep}
\end{equation}
where
\begin{equation}
\chi_{\mathbf i\mathbf j o}
=(-1)^{\mathbf j\cdot\mathbf F+o(\mathbf i\cdot\mathbf j)}.
\label{eq:foqcs-es-chi}
\end{equation}
Thus $\ket{L}=\ket{L_d}+\ket{L_s}$ and
$\ket{R}=\ket{R_d}+\ket{R_s}$. The sign of a
coupling is carried by the right preparation, whereas
$\chi$ implements field-address and orientation phases.
The two-orientation sum obeys
\begin{equation}
\sum_{o=0}^{1}(-1)^{o(\mathbf i\cdot\mathbf j)}
=1+(-1)^{\mathbf i\cdot\mathbf j},
\label{eq:foqcs-es-orientation}
\end{equation}
which cancels check masks of odd overlap.

\subsubsection{Explicit $N_v=3$ gate construction}

For the symmetric grid $(-V,0,V)$, the addresses
$00,01,10$ denote the velocity states and $F=11$
denotes the field. At $V=4.5$ and $k=0.4$,
\begin{equation}
\begin{gathered}
\mathbf h=(-1.8,0,1.8,0),\\
\boldsymbol\beta=(0,0,-0.9,-0.9),\\
(g_0,g_1,g_2)=(-g_\star,0,g_\star),
\end{gathered}
\label{eq:foqcs-es-nv3}
\end{equation}
with $g_\star=V\sqrt{\Delta v\,f_M(V)}$ and
$\alpha_F=1.8+4g_\star\simeq1.95265744$.
There are six ancillas $(j_0,j_1,i_0,i_1,b,o)$
and two system qubits $(s_0,s_1)$.
The initial $I$-register preparations are
\begin{equation}
\begin{aligned}
\ket{I_L}&=A\ket{00}+r\ket{01}+r\ket{11},\\
\ket{I_R}&=A\ket{00}+r\ket{01}-r\ket{11},
\end{aligned}
\label{eq:foqcs-es-I-prep}
\end{equation}
where $r=\sqrt{2g_\star/\alpha_F}$ and
$\vartheta=2\arccos A$. These states are generated
by $R_y(\vartheta)$ on $i_0$ and a controlled
$R_y(\pi/2)$ on $i_1$; $P_R$ additionally applies
$CZ(i_0,i_1)$.

A reversible zero test sets $b=1$ for $i\ne0$.
On $b=0$, the Walsh-mask register is prepared in
$(\ket{10}+\ket{11})/\sqrt2$, and $P_R$ supplies the
negative signs of $\beta_2$ and $\beta_3$.
On $b=1$, the operations prepare
$\ket{+}^{\otimes2}_J\ket{+}_o$.
The right preparation adds $CZ(b,j_0)$,
$CZ(b,j_1)$ and the two triple-controlled phases
$CCZ(o,i_0,j_0)$ and $CCZ(o,i_1,j_1)$.
The circuits for $P_R$ and $P_L$ are shown in
Fig.~\ref{fig:foqcs-es-preparations}; in the full
block encoding the latter is reversed to give
$P_L^\dagger$.

\subsubsection{Encoded block and numerical check}

The accepted operator is
\begin{equation}
\begin{split}
B_F&=(\bra{0^{2n+2}}\otimes I)
U_F(\ket{0^{2n+2}}\otimes I)\\
&=\bra{L}\,\mathrm{SELECT}\,\ket{R}.
\end{split}
\label{eq:foqcs-es-projection}
\end{equation}
The diagonal branch yields
$\sum_{\mathbf j}\beta_{\mathbf j}Z^{\mathbf j}/\alpha_F$.
The orientation sum produces, for each nonzero mask,
\begin{equation}
\begin{split}
&\frac{1}{N}\sum_{\mathbf j}
 (-1)^{\mathbf j\cdot\mathbf F}
 \bigl[1+(-1)^{\mathbf i\cdot\mathbf j}\bigr]
 Z^{\mathbf j}X^{\mathbf i}\\
&\qquad=\ket{F}\bra{F\oplus i}
 +\ket{F\oplus i}\bra{F}.
\end{split}
\label{eq:foqcs-es-identity}
\end{equation}
Consequently,
\begin{equation}
{B_F=H_{\rm es}/\alpha_F.}
\label{eq:foqcs-es-block}
\end{equation}
For the stated $N_v=3$ instance, the reconstructed
block differs elementwise from the target normalized
Hamiltonian by at most $1.6\times10^{-16}$ in the
independent logical-circuit check. This does not include
hardware transpilation or noise. Although the magnetized FOQCS–LCU construction is included in the block-encoding resource comparison, its explicit circuit realization is omitted here, as the magnetized time-evolution simulations presented in this work employ the structured QROM construction.
\end{document}